\documentclass[%
     aps,
     reprint,
     twocolumn,
   ]{revtex4-2}

\usepackage{myPackage}
\usepackage{myxrhyper}

\myexternaldocument[sm-]{build}{sm}

\begin{document}


\title{Limits of Geometric-Phase Engineering in Optical Cavities}

\author{Nicolas Kossowski}
\email{nicolas.kossowski@crhea.cnrs.fr}
\affiliation{Université Côte d'Azur, CNRS-CRHEA, Rue Bernard Gregory, Valbonne, 06650, France.}

\author{Rémi Colom}%
\affiliation{Université Côte d'Azur, CNRS-CRHEA, Rue Bernard Gregory, Valbonne, 06650, France.}
\author{Jean-Yves Duboz}%
\affiliation{Université Côte d'Azur, CNRS-CRHEA, Rue Bernard Gregory, Valbonne, 06650, France.}
\author{Patrice Genevet}%
\affiliation{Department of Physics, Colorado School of Mines, 1523 Illinois St., Golden, CO, 80401, USA. }%
\affiliation{Université Côte d'Azur, CNRS-CRHEA, Rue Bernard Gregory, Valbonne, 06650, France.}
\author{Samira Khadir}%
\affiliation{Université Côte d'Azur, CNRS-CRHEA, Rue Bernard Gregory, Valbonne, 06650, France.}%

\date{\today}

\begin{abstract}
Spatially rotating the optical axis of an anisotropic medium provides a widely used method of imprinting geometric phases on light. Whether the eigenmodes of an optical cavity follow the same prescription remains an open question, since their spatial profiles and eigenfrequencies must be determined self-consistently. Here, we investigate this correspondence in a slab with spatially rotating anisotropy. Using a synthetic gauge formulation and quasinormal-mode perturbation theory, we identify two families of eigenmodes with markedly different sensitivities to higher-order spatial harmonics. For one family, the hybridization of counterpropagating transverse-electric and transverse-magnetic modes produces opposite circular polarizations at opposite transverse momenta. We show how this correspondence progressively breaks down as the rotation rate increases and identify a characteristic scale set by the competition between modal dispersion and material anisotropy. Full-wave simulations confirm the predicted evolution of the complex eigenfrequencies and polarization states. Our results establish conditions for geometric-phase engineering of optical cavity modes and demonstrate that paraxiality alone does not ensure adiabatic following.
\end{abstract}

\maketitle


\section{Introduction}
Flat optics has provided new opportunities to control of spatial properties of light. Metasurfaces have been developed by engineering the local electromagnetic response of subwavelength structures to enable precise control over amplitude, phase and polarization of an incident light \cite{yu_light_2011, arbabi_dielectric_2015}. Among, the various approaches to wavefront engineering, the geometric phase, also referred to as the Pancharatnam-Berry (PB) phase \cite{pancharatnam_generalized_1956-1, berry_quantal_1984}, has attracted considerable attention. Rotating a birefringent optical element through an angle $\theta$ imparts a geometric phase of $2\theta$ to the circularly polarized component of light that reverses its handedness \cite{bomzon_formation_2001}. This simple relationship underlies the design of a broad class of optical elements, from polarization gratings to metalenses \cite{khorasaninejad_metalenses_2016}.

Initially exploited in local metasurfaces, this principle has subsequently been extended to nonlocal resonant structures supporting spatially extended optical modes \cite{overvig_chiral_2021, malek_multifunctional_2022}. Related concepts have enabled spin-dependent control of quantum emitters \cite{rong_photonic_2020} and thermal radiation \cite{dahan_geometric_2010, nolen_local_2024}. Its potential for engineering optical cavity modes has been illustrated to demonstrate valley-addressable lasing \cite{duan_valley-addressable_2023}. These developments highlight the potential of geometric-phase engineering for controlling light directly at the source.

The geometric nature of the PB phase is commonly illustrated using the Poincaré sphere, \textit{i.e.} the space of polarization of light propagating along a common direction. When polarization state traces, \textit{adiabatically}, a closed loop on the surface of the sphere, the light acquires a phase retardation equals to half the solid angle enclosed by the loop on the sphere \cite{pancharatnam_generalized_1956-1, berry_quantal_1984}. This conventional interpretation considered here relies on two approximations : (i) the \textit{paraxial approximation}, which allows the polarization states to be compared with respect to a common propagation direction within the Jones formalism; (ii) the \textit{adiabatic approximation}, under which the polarization state evolves sufficiently slowly relative to a characteristic scale that remains to be identified.

Extending this phase engineering methodology to spatially extended optical eigenmodes raises a two subtle questions. Since an eigenmode samples the anisotropy over a finite region of space, its polarization at a given position depends on the electromagnetic field throughout the structure. Under what conditions does the polarization of such a mode follow the local orientation of the anisotropy, and what determines the breakdown of this correspondence? Moreover, as the geometric-phase formalism provides an intuitive relationship between polarization and phase, it does not predict how the spatial perturbation modify the eigenfrequencies of the modes. Current design strategies for nonlocal metasurfaces can rely on precomputed librairies of perturbed meta-units to establish the relationship between local perturbations and the resonant optical response \cite{overvig_selection_2020, malek_multifunctional_2022}. A self-consistent electromagnetic framework is therefore needed to establish the physical conditions under which geometric-phase engineering can be applied to optical cavity modes.

In this letter, we revisit geometric-phase engineering from the perspective of synthetic gauge potentials, building on related developments in anisotropic optical waveguides \cite{jisha_waveguiding_2023} and synthetic spin--orbit Hamiltonians in optical cavities \cite{rechcinska_engineering_2019}. Starting from the electromagnetic eigenmode problem, we establish a framework in which the spatial orientation of the material anisotropy acts as a synthetic gauge potential. Our framework is formulated for optical modes without invoking either the paraxial or the adiabatic approximation. Using a twisted anisotropic slab as a model system, we investigate the relationship between the eigenmodes of twisted and untwisted optical cavities. Combining perturbation theory and full-wave numerical simulations, we determine how the synthetic gauge potential modifies the complex eigenfrequencies and polarization states of the optical modes. Rather than imposing adiabaticity as an initial assumption, we show that the adiabatic regime emerges from the competition between modal dispersion and material anisotropy.

We first introduce the concept of synthetic gauge potentials and derive the gauge-covariant Helmholtz equation underlying our framework. We then employ perturbation theory to determine the complex eigenfrequencies and polarization states of the modes in the presence of the synthetic gauge potential. Finally, we validate our theoretical predictions against numerical simulations and discuss the conditions governing adiabaticity.

\section{Synthetic Gauge Potentials from Twisted Anisotropy}\label{sec:gauge_covariant}

\begin{figure*}
    \centering
    \includegraphics{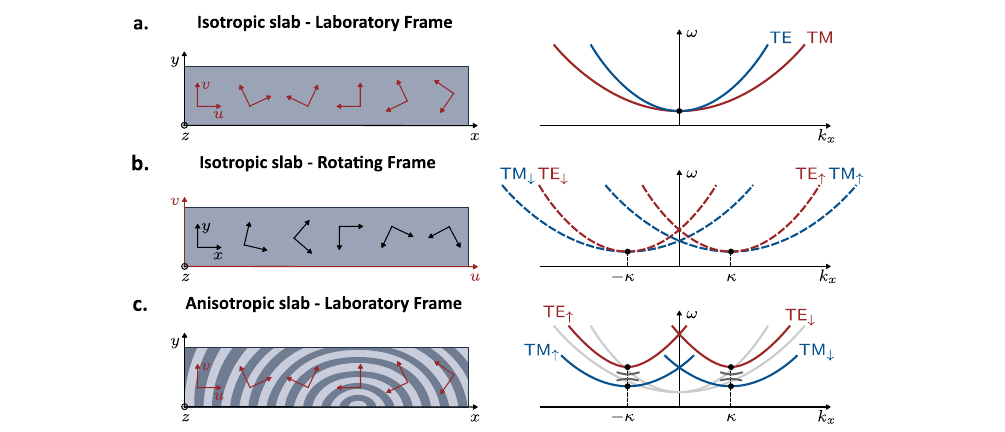}
    \caption{\textbf{Gauge symmetry and synthetic gauge potential in a slab.} (a) Schematic representation of an isotropic slab and its modes dispersion from the frame of the laboratory. The laboratory frame is associated with the global coordinate system $(x,y,z)$ (black).  The rotating frame is associated with the local coordinate system $(u,v,w)$ (red). In the laboratory frame, the dispersion curves of the transverse electric (TE) and transverse magnetic (TM) modes are centered at the origin. (b) Schematic representation of the isotropic slab and its modes dispersion from the rotating frame for a linear rotation of the local base, $\theta=\kappa x$. The parabolic dispersion curves exhibit spin-dependent momentum shifts of $-\kappa$ and $\kappa$ respectively. (c) Schematic representation of the twisted anisotropic slab in the frame anisotropy with linearly rotating anisotropic axis. As in the rotating frame, the parabolic dispersion bands are both momentum shifted in $-\kappa$ and $\kappa$ and frequency shifted around $\omega(\kappa)$ of the isotropic slab, and a gap opens, accompanied by additional bands (gray).}
    \label{fig:figure_1}
\end{figure*}

Before addressing the twisted anisotropic slab, we consider the simpler case of an isotropic slab to introduce the concepts of gauge potentials and gauge symmetry. The slab is made of an homogeneous isotropic material, with permittivity $\bar{\varepsilon}$. In the frame of the laboratory, it is described by the global basis $(\unitv{x},\unitv{y},\unitv{z})$, as illustrated in Fig.~\ref{fig:figure_1} (a). The optical modes are solutions of the source-free Helmholtz equation, 
\begin{equation}
    \nabla\times\nabla\times\mathbf{E} - \frac{\omega^2}{c^2} \bar{\varepsilon} \mathbf{E} = 0,
    \label{eq:iso_helmholtz_lab}
\end{equation}
and can be classified as transverse electric (TE) or transverse magnetic (TM) modes.

Alternatively, we can introduce a local basis $(\unitv{u},\unitv{v},\unitv{w})$ that is rotated by an angle $\theta(\bm{r})$ at every point of space $\bm{r}$. We refer to the description in this position-dependent basis as the \textit{rotating frame}. Because the material is isotropic, its permittivity is invariant under rotation, $\bar{\varepsilon} = R[\theta(\bm{r})]\bar{\varepsilon}R[\theta(\bm{r})]^\intercal$. The Helmholtz equation in the rotating frame, can therefore be written as
\begin{equation}
    \tilde{\nabla}\times\tilde{\nabla}\times\tilde{\mathbf{E}} - \frac{\omega^2}{c^2} \bar{\varepsilon} \tilde{\mathbf{E}} = 0,
    \label{eq:iso_helmholtz_inertial}
\end{equation}
where the transformed curl operator is defined by $\tilde\nabla = R[\theta(\bm{r})]^\intercal \nabla \times R[\theta(\bm{r})]$ and the electric field by $\tilde{\mathbf{E}} = R^\intercal[\theta(\bm{r})]\mathbf{E}$. In this description, $(\unitv{u},\unitv{v},\unitv{w})$ defines the global base of vectors, whereas $(\unitv{x},\unitv{y},\unitv{z})$ is locally rotated by $-\theta(\bm{r})$, as illustrated in Fig.~\ref{fig:figure_1}(b). Despite being expressed in different frames, Eqs.~\eqref{eq:iso_helmholtz_lab} and \eqref{eq:iso_helmholtz_inertial} retain the same forms under the transformations $\nabla \rightarrow \tilde{\nabla}$ and $\mathbf{E}\rightarrow \tilde{\mathbf{E}}$.

For a linear rotation $\theta(x) = \kappa x$, the dispersion curves exhibit spin-dependent momentum shifts $\pm \kappa$. In the rotating frame, each mode can be expressed as the superposition of two waves with opposite transverse wavevectors and opposite spins, known as the Rashba effects \cite{shitrit_spin-optical_2013}. Although the mathematical description of the modes changes, the underlying physics remains the same. This freedom reflects a gauge symmetry, namely a redundancy in the mathematical description of the modes of the isotropic slab. The local orientation of the basis in which the material is described thus acts as a gauge. This gauge symmetry arises from the absence of principal axis in the isotropic material, together with the gauge invariance of the boundary conditions at the two planar interfaces.

Introducing twisted anisotropy in the slab selects a spatially varying local orientation of the optical axes of the material. The system can then be described in a manner analogous to that of the isotropic slab in the rotating frame, see Fig.~\ref{fig:figure_1}(c). To make the gauge potential explicit and investigate its effect on the modes, we derive from Eq.~\eqref{eq:iso_helmholtz_inertial}, a \textit{gauge covariant} Helmholtz equation, see Suppl. Mat.~\ref{sm-sec:gauge_covariant}, 
\begin{widetext}
\begin{equation}
    \left[ \left( \frac{\partial}{\partial x} - i A_{z,x}\sigma_z \right)^2 + \left( \frac{\partial}{\partial y} - i A_{z,y}\sigma_z \right)^2 + \left( \frac{\partial}{\partial z} - i A_{z,z} \sigma_z \right)^2 + \frac{\omega^2}{c^2} \bar{\varepsilon} + \frac{\omega^2}{c^2} \Delta\varepsilon \left( 1+\frac{D(\bm{A}_z)}{2\bar{\varepsilon} k^2}\right)\sigma_x \right] \psi = 0.
    \label{eq:helmholtz_covariant}
\end{equation}
\end{widetext}
where $\bm{A}_z$ is the gauge potential, $(\sigma_\alpha)_{\alpha=x,y,z}$ the Pauli matrices and the pseudo-spin
\begin{equation}
    \psi = 
    \begin{bmatrix}
        \psi_{\uparrow}\\
        \psi_{\downarrow}
    \end{bmatrix}
    = \frac{1}{\sqrt{2}}
    \begin{bmatrix}
        E_x - i E_y\\
        E_x + i E_y
    \end{bmatrix},
    \label{eq:base_spin}
\end{equation}
is the projection of the electric field in the plane of the metasurface, expressed in the rotation basis. The gauge potential dependent term $D(\bm{A}_z)$ accounts for the non-zero divergence of the electric field since the material is anisotropic.

Several features of Eq.~\eqref{eq:helmholtz_covariant} are worth emphasizing. First, it involved only the components $(E_x, E_y)$ of the electric field projected on the slab plane. Since Eq.~\eqref{eq:helmholtz_covariant} the third component $E_z$ of the electric field lies along the rotation axis, it is invariant under the rotation of the basis about the $z$-axis and does not couple directly to the synthetic gauge potential. We emphasize that, in our formalism, the pseudo-spin does not correspond to the polarization state of the mode, as often used in conventional description of PB phase. Only in the paraxial approximation, the pseudo-spin correspond to circularly polarized light. Second, the spatial derivatives contain additional terms, $-iA_{z,\alpha}\sigma_z$, which account for the freedom to vary the orientation of the principal axis of the material. The three components of the gauge potential $\bm{A}_z$, namely $(A_{zx}, A_{zy}, A_{zz})$, describe the rotation about the $z$ axis along the three independent spatial directions $(x,y,z)$. Third, the anisotropy enters through the term $\Delta\varepsilon (1 + \frac{D(\theta)}{2\bar{\varepsilon} k^2}) \sigma_x$, which couples the two spin components. Finally, and most importantly for our approach, under the gauge transformation $\bm{A}_z \rightarrow \bm{A}_z + \nabla\theta$, then $D(\bm{A}_z) \rightarrow \exp(i\theta\sigma_z) D(\bm{A}_z) \exp(-i\theta\sigma_z) $, and consequently the modes transform as
\begin{equation}
    \psi \rightarrow \exp\left[i\theta(\bm{r})\sigma_z\right]\psi.
    \label{eq:gauge_transformation}
\end{equation}
The phase factor $\exp\left[i\theta(\bm{r})\sigma_z\right]$ is geometric in origin, as it arises from a gauge transformation. Unlike the scalar phase factor associated with the conventional $U(1)$ gauge symmetry of polarization states, it is a matrix in $SU(2)$, as indicated by the presence of the Pauli matrix $\sigma_z$. The two spin components therefore acquire opposite phase profiles. This $SU(2)$ structures is reminiscent of the three-dimensional rotational symmetry $SO(3)$ of an unbounded isotropic material, for which rotations about any axis leave the physics invariant. Introducing the two planar interfaces of the slab reduces the rotational symmetry to a $U(1)$ subgroup associated with a single gauge potential $\bm{A}_z$.

The central idea behind Eq.~\eqref{eq:gauge_transformation} is that locally twisting the axes of anisotropy provides a means of controlling the phase profiles of optical cavity modes. This suggest that the modes of the twisted structure may be related to those of the corresponding untwisted system. Particular attention must be paid to the distinction between active and passive rotations. A passive rotation of the local basis by an angle $\theta$ is mathematically equivalent, at the level of the field components, to an active rotation of the polarization vector by an angle $-\theta$. Consequently, while the gauge transformation $\exp(i\theta\sigma_z)$ describes the change from the laboratory frame to the rotating frame, its inverse describes an active rotation of the polarization vector by $\theta$. In the adiabatic regime, where the polarization locally follows the orientation of the material anisotropy, the eigenmodes of the physically twisted cavity are therefore approximately related to those of the untwisted cavity through $\exp(-i\theta\sigma_z)$.

However, the physical rotation of the anisotropy modifies the electromagnetic operator, because the unitary transformation $\exp\left[i\theta(\bm{r})\sigma_z\right]$ does not commute with the anisotropy term $\Delta\varepsilon \sigma_x$. Consequently, the eigenfrequencies of the Helmholtz operators of the twisted and untwisted anisotropic system may differ. This is the reason we twisting anisotropy induces a \textit{synthetic} gauge potential. In the following section, we use perturbation theory to determine how these deviations affect the eigenfrequencies and polarization states of the modes.

For a linear rotation of the anisotropy, $\theta(x)=\kappa x$, an ideal gauge-transformed mode consists of two spatial harmonics with opposite transverse momenta, each associated with a distinct spin component,
\begin{equation}
    \tilde{\psi}(\bm{r}) \approx \exp[-i\theta(\bm{r})\sigma_z].\psi(\bm{r})
\end{equation}
These properties provide signatures of the gauge transformation that can be used to identify the corresponding modes in a physically twisted anisotropic cavity. 

\section{Perturbative Description of Synthetic gauge potentials}\label{sec:perturbation_theory}

\begin{figure}
    \centering
    \includegraphics{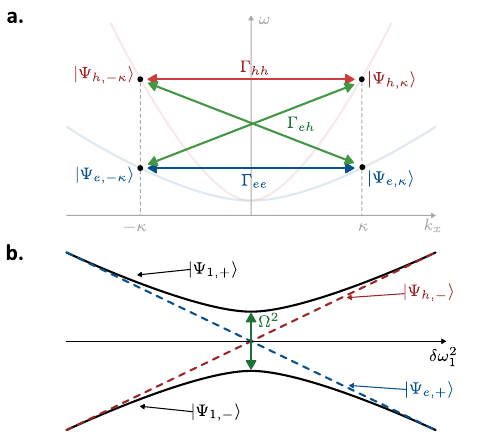}
    \caption{Caption}
    \label{fig:figure_2}
\end{figure}

The perturbative analysis serves two purposes. First, it allows us to quantify the frequency shifts induced by the physical rotation of the anisotropy. Second, and more importantly, it provides the composition of the perturbed eigenmodes in terms of the modes of the untwisted cavity. This composition enables us to investigate whether the perturbed eigenmodes retain the spin-dependent momentum structure predicted by the gauge transformation.

We consider the twisted anisotropy as a perturbation of an isotropic slab of permittivity $\bar{\varepsilon}$ restricting our analysis to a linear rotation $\theta(x) = \kappa x$, corresponding to the metadeflector depicted in Fig.~\ref{fig:figure_1}(c). The rotation introduces a spatial period $\tilde{\Lambda} = \pi/\kappa$ such that the modes of the system are Bloch modes, with Bloch wavevector $k_x$. Motivated by the synthetic gauge potential interpretation, we focus on the modes at the edge of the Brillouin zone, $k_x = \kappa$.

The eigenmodes of the isotropic slab constitute our basis for the perturbative analysis. These quasi-normal modes (QNMs) \cite{sauvan_modal_2014,muljarov_resonant-state_2016}, denoted by $\ket{\Psi_{p,k_x}}$, can be determined semi-analytically. Here, $p=e,h$ denotes the TE and TM modes, respectively. Within each family, modes associated with distinct spatial harmonics $\ket{\Psi_{p,(2n+1)\kappa}}$ are orthogonal. Details of the calculation and normalization of the QNMs are provided in the Suppl. Mat.~\ref{sm-sec:perturbation_theory}.

At $k_x=\kappa$, the perturbed eigenmodes can be expanded in terms of the unperturbed modes $\ket{\Psi_{p,(2n+1)\kappa}}$. The linear rotation of the anisotropy couples only consecutive spatial harmonics, as illustrated in Fig.~\ref{fig:figure_2}(a). At large $\kappa$, the spectral separation between the modes allows us to restrict the projection subspace to the four modes$(\ket{\Psi_{e,\kappa}},\ket{\Psi_{e,-\kappa}},\ket{\Psi_{h,\kappa}},\ket{\Psi_{h,-\kappa}})$. At smaller $\kappa$, higher-order spatial harmonics must generally be included. Nevertheless, as we show below, the eigenmodes associated with the gauge-transformed solutions remain largely insensitive to these higher-order contributions. We therefore focus on the four-mode subspace, which allows us to derive analytical expressions for these eigenmodes.

To account for the initial frequency splitting between the TE and TM modes, we introduce an additional effective perturbation, yielding the total perturbation operator,
\begin{equation}
    H^{(1)} = \delta H(\omega_e)
    - \frac{\omega_h^2(\kappa)-\omega_e^2(\kappa)}
    {c^2\Delta\varepsilon}\Pi_h,
\end{equation}
where $\Pi_h$ denotes the projector onto the TM modal subspace. The derivation of this effective operator is provided in Suppl. Mat.~\ref{sm-sec:perturbation_theory}. Projecting this operator onto the four-mode subspace yields the first-order eigenvalue problem \cite{cohen-tannoudji_quantum_1991}, 
\begin{equation}
    C \bm{a}^{(0)} =  E^{(1)}\bm{a}^{(0)},
    \label{eq:eigensystem}
\end{equation}
where $C = [\braket{\Psi_{p,\kappa+2n\kappa} | H^{(1)}| \Psi_{q,\kappa+2m\kappa}}]_{(p,q),(n,m)}$ is the effective perturbation matrix with coefficient, $\bm{a}^{(0)}$ contains the modal expansion coefficients, and $E^{(1)}$ is the first-order eigenvalue correction.

Introducing the symmetric and antisymmetric basis of standing waves, $(\Psi_{e,+}, \Psi_{h,-}, \Psi_{e,-}, \Psi_{h,+})$, with
\begin{equation}
    \ket{\Psi_{p,\pm}} = \frac{1}{\sqrt{2}} \left(\ket{\Psi_{p,\kappa}} \pm \ket{\Psi_{p,-\kappa}}\right),
\end{equation}
the effective perturbation matrix is expressed by
\begin{equation}
    C = \frac{1}{2} \frac{\omega_e^2(\kappa)}{c^2} 
    \begin{bmatrix}
	-\Gamma_{ee} &  i\Gamma_{eh} &  0 &  0\\
	-i\Gamma_{eh} & \Delta-\Gamma_{hh} &  0 &  0\\
	0 & 0 & \Gamma_{ee} & -i\Gamma_{eh}\\
	0 & 0 &  i\Gamma_{eh} &  \Delta+\Gamma_{hh}\\
    \end{bmatrix},
\end{equation}
where $\Gamma_{ee}$ and $\Gamma_{hh}$ are the coupling coefficients between counter-propagating TE and TM modes, respectively, and $\Gamma_{eh}$ is the coupling coefficient between the TE and TM modes, as illustrated in Fig.~\ref{fig:figure_2} (a), and $\Delta=-\frac{2}{\Delta\varepsilon}\frac{\omega_h^2(\kappa)-\omega_e^2(\kappa)}{\omega_e^2 }$ accounts for the TE-TM splitting. The block-diagonal structure of the effective perturbation matrix allows the system to be decomposed into two independent subsystems, $C_1$ and $C_2$, each consisting of TE and TM standing waves of opposite parity. The standing-wave character of the modes can be understood in terms of spin-dependent momentum shifts induced by the gauge potential, as discussed in~\ref{sec:gauge_covariant}.

Focusing on the first block diagonal block $C_1$ of the effective perturbation matrix, we can rewrite,
\begin{equation}
    C_1 - \frac{1}{2} \text{Tr}[C_1]= 
    \frac{1}{2c^2}
    \begin{bmatrix}
	  -\delta\omega_1^2&  i\Omega^2\\
	-i\Omega^2 & \delta\omega_1^2
    \end{bmatrix},
    \label{eq:coupling_c1}
\end{equation}
where $\delta\omega_1^2 = \frac{1}{2}\omega_e^2(\Delta+\Gamma_{ee}-\Gamma_{hh})$ and $\Omega^2 = \omega_e^2 \Gamma_{eh}$. The traceless form of the effective perturbation matrix in Eq.~\eqref{eq:coupling_c1} is formally analogous to the Jaynes--Cumming Hamiltonian describing the atom--cavity interactions in the strong-coupling regime \cite{haroche_exploring_2006}. The term $\delta\omega_1^2$ is plays the role of a detuning, and the term $\Omega^2$ that of a Rabi frequency. Note, however, that both quantities have the dimensions of a squared frequency and are complex-valued. Adopting the terminology of quantum electrodynamics, the TE and TM standing of opposite parity $(\Psi_{e,+}, \Psi_{h,-})$ constitute the \textit{bare} states of the system, while the eigenmodes resulting from their coupling constitute the \textit{dressed} states $\ket{\Psi_{1,\pm}}$, illustrated in Fig.~\ref{fig:figure_2} (b),
\begin{subequations}
    \begin{empheq}[left=\empheqlbrace]{align}
        \label{eq:dressed_states_a}
        \ket{\Psi_{1,+}} &= \cos\varphi_1 \ket{\Psi_{e,+}} + \sin\varphi_1 e^{i\chi_1}\ket{\Psi_{h,-}},\\
        \ket{\Psi_{1,-}} &= \sin\varphi_1 \ket{\Psi_{e,+}} + \cos\varphi_1 e^{-i\chi_1}\ket{\Psi_{h,-}}.
        \label{eq:dressed_states_b}
    \end{empheq}
\end{subequations}
The degree of hybridization and the relative phase between the bare states are characterized by the angles $\varphi_1$ and $\chi_1$, respectively, given by
\begin{align}
    \nonumber
    \tan\varphi_1 = \abs{\frac{\delta\omega_1^2+\sqrt{\delta\omega_1^4+\Omega^4}}{\Omega^2}},
    \quad\text{and}\quad\\
    \chi_1 = \arg\left[ \frac{\delta\omega_1^2+\sqrt{\delta\omega_1^4+\Omega^4}}{i \Omega^2} \right].
\end{align}
The corresponding eigenfrequencies satisfy
\begin{equation}
    \omega_{1,\pm}^2 =  \left(\omega_{e,+}^\prime\right)^2  - \frac{\Delta\varepsilon}{2}\delta\omega_1^2 \mp \frac{\Delta\varepsilon}{2} \sqrt{ \delta\omega_1^4 + \Omega^4 }
    \label{eq:pertu_omega_1}
\end{equation}
with $\left(\omega_{e,+}^\prime\right)^2 = \omega_{e}^2 \left( 1 + \frac{1}{2} \Delta\varepsilon  \Gamma_{ee} \right)$, the squared frequency of the TE standing wave in the absence of TE--TM coupling.

The modal composition therefore governed by the relative strength of the effective detuning detuning $\delta\omega_1^2$ and coupling $\Omega^2$. The former accounts for both the intrinsic TE--TM frequency splitting and the coupling between counter-propagating waves of the same polarization, whereas the latter accounts for the anisotropy-induced coupling between TE and TM modes. In the limit of weak detuning, $\abs{\delta\omega_1^2}\ll\abs{\Omega^2}$, the dressed states approach equal-weight superpositions of TE and TM standing waves with opposite parity and phase quadrature. The two diffraction orders approach circular polarization states of opposite handedness. We thus recover the characteristic spin-dependent momentum structure predicted by the gauge transformation.

The polarization state of each diffraction order therefore provides a means of quantifying the TE--TM hybridization and, consequently, assessing the validity of the gauge-transformed description. To characterize this polarization state, we introduce the normalized Stokes parameters,
\begin{align}
    \nonumber
    S_{1} = \cos2\varphi_1, &\quad
    S_{2} = \sin2\varphi_1 \cos\chi_1,\\
    &\text{and}\quad S_{3} = \sin2\varphi_1 \sin\chi_1.
    \label{eq:stokes_parameters}
\end{align}
In particular, $\abs{S_3}$ provides a measure of the degree of circular polarization of the diffraction order, with $\abs{S_3}=1$ corresponding to maximal hybridization with the two bare states in phase quadrature.

\section{Identification of Gauge-Engineered Modes}

\begin{figure*}
    \centering
    \includegraphics{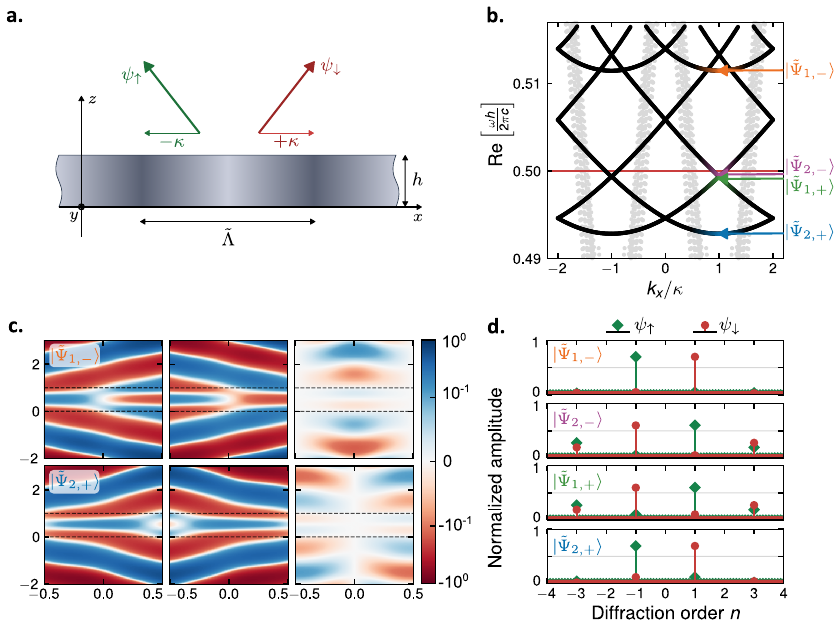}
    \caption{\textbf{Modes of twisted anisotropic slab by finite-element methods.} (a) Schematic of the simulated slab with anisotropy $\Delta\varepsilon = 0.15$, and average permittivity $\bar{\varepsilon} = 4$. The thickness is specified by the Fabry--Pérot mode index $M=2$. A linear rotation of the anisotropy deflects light at angle of \SI{10}{degree}, corresponding to $\kappa/k \approx 0.17$. (b) Band structure of the anisotropic slab. The black bands represent the real parts of the eigenfrequencies of the modes, centered at $\kappa$ and $-\kappa$, as in the rotating frame description. The four bands highlighted by colors (blue, purple, green and orange) correspond to the the modes identied by perturbation theory. The gray points represent spurious perfectly matched layer modes. The red line indicates the frequency of the Fabry--Pérot mode of the isotropic slab at $\Gamma$ point, $\real[\omega] h /(2\pi c) = 0.5$. (c) Real part of the electric field of the modes $\ket{\tilde{\Psi}_{1,-}}$ and $\ket{\tilde{\Psi}_{2,+}}$ represented in spin basis defined in Eq.~\eqref{eq:base_spin}. (d) Diffraction orders of the modes at $\kappa$.}
    \label{fig:figure_3}
\end{figure*}

Having established the perturbative description of the modes, we now investigate whether the physically twisted anisotropic slab supports eigenmodes exhibiting the spin-dependent momentum structure predicted by the gauge transformation. For this purpose, we perform full-wave finite-element simulations and analyze the modal dispersion, electric-field distributions, and spin-resolved spatial harmonics.

As a reference system, we consider an isotropic slab with permittivity $\bar{\varepsilon} = 4$. We focus on the Fabry--Pérot mode of index $M=2$, which sets the reference frequency for the chosen slab thickness. At $k_x = 0$, the real part of its eigenfrequency in normalized units is $\real[\omega] h /(2\pi c) = 0.5$ and the wavevector is $k=\real[\omega]/c$. Figure~\ref{fig:figure_3}(a) depicts the perturbed slab, with a twisted anisotropy of $\Delta\varepsilon = 0.15$ and $\kappa/k \approx 0.17$, corresponding to a deflection angle of \SI{10}{\degree}.

The band structure of the slab is shown in Fig.~\ref{fig:figure_3}(b). The four bands highlighted in colors correspond to the modes $\ket{\tilde{\Psi}_{1,\pm}}$ and $\ket{\tilde{\Psi}_{2,\pm}}$ at $\kappa$, and identified in our theoretical analysis. Their dispersion curves exhibit extrema at $k_x = \pm\kappa$, consistent with the standing-wave character of the corresponding eigenmodes. 

The electric fields of the uppermost and lowermost bands, $\ket{\tilde{\Psi}_{1,-}}$ and $\ket{\tilde{\Psi}_{2,+}}$, are displayed in Fig~\ref{fig:figure_3}(c), in the spin basis. Expressing the components in the spin-basis reveals that the two spin components carry opposite in-plane momenta, as predicted by the gauge transformation. The spin-up $\psi_{\uparrow}$ is associated with a $-\kappa x$ phase profile whereas the spin-down $\psi_{\downarrow}$ is associated with $\kappa x$. Furthermore, the spatial distributions of $E_z$ component, originating from the TM mode of the isotropic slab, reveal the distinct parity of the two eigenmodes. The mode $\ket{\tilde{\Psi}_{1,-}}$ is the superposition of odd TM mode $\ket{\Psi_{h,-}}$ and even TE mode $\ket{\Psi_{e,+}}$, whereas $\ket{\tilde{\Psi}_{2,+}}$ is the superposition of even TM mode $\ket{\Psi_{h,+}}$ and odd TE $\ket{\Psi_{e,-}}$.

This spin-dependent momentum structure is further evidenced by the decomposition into diffraction orders shown in Fig.~\ref{fig:figure_3} (d). While the intermediate bands exhibit contributions from higher-order spatial harmonics, the eigenmodes associated with the lowermost and uppermost bands, $\ket{\tilde{\Psi}_{2,+}}$ and $\ket{\tilde{\Psi}_{1,-}}$, are predominantly composed of the $\pm 1$ diffraction orders, with each order dominated by a distinct spin component. The preceding results reveal two distinct families of modes. While the intermediate modes exhibit coupling to higher spatial harmonics, the modes associated with the uppermost and lowermost bands predominantly retain the spatial harmonic structure predicted by the gauge transformation.

\section{Discussion}

\begin{figure*}
    \centering
    \includegraphics{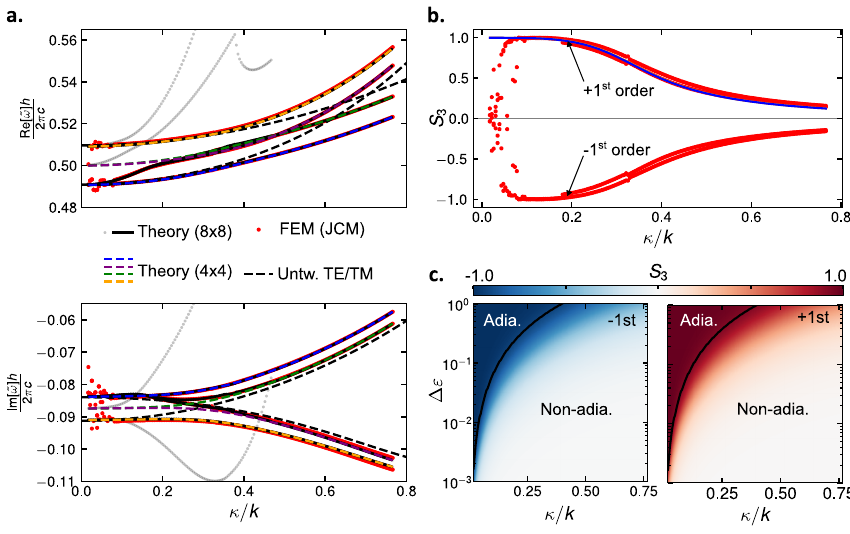}
    \caption{\textbf{Stokes Parameters and Adiabaticity.} (a) Real (top) and imaginary (bottom) parts of the eigenfrequencies as function of the $\kappa/k$. The gray points and solid black curves represent the solutions of the $8\times 8$ eigenvalue problem, comprising modes at $\pm 3\kappa$ in the subspace of solution. The blue dashed lines represents the solutions of the $4x4$ eigenvalue problem obtained from the reduced coupling matrices Eq.~\eqref{eq:coupling_c1}. The red points denote the eigenfrequencies obtained from finite-element method. The dashed black curves represent the TE and TM modes of the untwisted anisotropic slab. (b) Stokes parameter $S_3$ of the $1$-st diffraction orders of the modes $\ket{\tilde{\Psi}_{1,-}}$ (orange) and $\ket{\tilde{\Psi}_{2,+}}$ (blue). Both have positive handedness $S_3 > 0$. The red points represent the Stokes parameter $S_3$ of the $\pm1$-st diffraction orders obtained with full wave simulation. (c) Stokes parameter $S_3$ of the $\pm 1$-st diffraction orders of the mode $\ket{\tilde{\Psi}_{1,-}}$ as function of $\kappa/k$ and the anisotropy $\Delta\varepsilon$. The black curve indicates the crossover condition $\omega_B = \omega_L$.}
    \label{fig:figure_4}
\end{figure*}

We investigate the robustness of the gauge correspondence as a function of the spatial rotation rate and the strength of the anisotropy. Figure~\ref{fig:figure_4} (a) compares the complex eigenfrequencies $\tilde{\omega}$ obtained from perturbation theory and finite-element simulations for different deflection angles. The two approaches generally agree well, supporting the theoretical description, although deviation are visible at the smallest deflection angles where the small spectral separation between the modes complicates their numerical identification.

Two distinct behaviors emerge among the four bands of interest. The uppermost and lowermost bands are accurately described by the eigenfrequencies $\omega_{1,-}$ and $\omega_{2,+}$ of the reduced perturbation matrices $C_1$ and $C_2$, respectively. At small deflection angles, their eigenfrequencies approach those of the corresponding modes of the untwisted anisotropic slab. By contrast, the intermediate bands are accurately described by the four-mode model only at sufficiently large deflection angles, where higher-order spatial harmonics are spectrally separated. As $\kappa$ decreases, the $\pm3$ spatial harmonics must be included in the projection subspace, as illustrated in  Fig.~\ref{fig:figure_3} (d). Extending the projection subspace from four to eight modes yields the additional solutions shown as gray points for $\kappa/k < 0.5$, and black solid lines deviate from the prediction of the four-mode model, and merge with the lowermost band.

Remarkably, within first-order perturbation theory, the uppermost and lowermost bands remain unaffected by the inclusion of higher-order spatial harmonics. This property follows from structure of the perturbation matrix $C$ in the dressed-states basis, where it separates into a $2\times 2$ block associated with these two bands, and a block-tridiagonal matrix associated with higher order spatial harmonics, see Suppl. Mat. ~\ref{sm-sec:perturbation_theory}. This isolation explains why the reduced description remains applicable to the two modes of interest, $\ket{\tilde{\Psi}_{1,-}}$ and $\ket{\tilde{\Psi}_{2,+}}$ even when higher-order contributions become significant for other bands. These two modes can be interpreted as the gauge-transformed modes of the untwisted anisotropic slab.

Turning to the polarization properties of these two modes, Fig.~\ref{fig:figure_4} (b) shows the evolution of the Stokes parameter $S_3$ of their diffraction orders, as function of the deflection angle. The analytical predictions of Eq.~\eqref{eq:stokes_parameters} generally agree well with the finite-element simulation results. For each eigenmode, the two diffraction orders exhibit opposite handedness, consistent with their spin-dependent propagation directions. Furthermore, $\abs{S_3}$ approaches unity at small deflection angles, corresponding to maximal TE--TM hybridization and yielding circular polarization state. Conversely, increasing the deflection angle increases the relative importance of the detuning, and the eigenmodes progressively approach the linearly polarized bare states.

To determine the regime in which the system is better described in terms of dressed states or bare states, we look at the domain of application of perturbation theory presented in section~\ref{sec:perturbation_theory} for the $4\times 4$ system. The description with only the four fundamental mode cease when the difference in effective energy between these modes and the next higher order spatial harmonic at $3\kappa$ becomes of the order of magnitude of the perturbation,
\begin{equation}
    \Delta\varepsilon \abs{\omega_e(\kappa)}^2 \abs{\Gamma_{eh}} < \frac{1}{2} \abs{\omega_e^2(3\kappa) - \omega_e^2(\kappa)},
    \label{eq:pertu_cond_validity}
\end{equation}
which, with a Taylor expansion, transforms into 
\begin{equation}
    \Delta\varepsilon \real[\omega_e(\kappa)] \abs{\Gamma_{eh}} < 2\kappa v_g(\kappa),
    \label{eq:pertu_cond_explicit}
\end{equation}
where $v_g(\kappa) = \left.\frac{d\omega_e}{dk_x}\right|_{\kappa}$ is the group velocity of the mode at $\kappa$. Posing $\omega_L = \Delta\varepsilon \abs{\Gamma_{eh}} \abs{\omega_e(\kappa)}$, we recognize a Larmor frequency of precession of the spin $\psi$ around the pseudo-magnetic field, with amplitude $\Delta\varepsilon$ \cite{jisha_waveguiding_2023} and rotating with angular frequency $\omega_B = 2\kappa v_g(\kappa)$. The adiabatic condition is reached when \cite{bohm_geometric_2003},
\begin{equation}
    \frac{\omega_B}{\omega_L} \ll 1.
    \label{eq:adiabatic_cond}
\end{equation}
In the adiabatic approximation, spin precesses much faster than the magnetic rotates, meaning that in our system, the angular frequency of the electric field, associated to the Rabi frequency, is much larger than the frequency of the standing wave. In the limit of small angles, this is always satisfied since the period of lattice period becomes infinitely large.

The condition of adiabaticity~\eqref{eq:adiabatic_cond} shows that the gauge correspondence between the modes of the twisted and untwisted anisotropic slab results from the interplay between the modal dispersion and the anisotropy of slab. In Fig.~\ref{fig:figure_4} (c), we show the evolution of the $S_3$ parameters of the diffraction order of the gauge mode $\ket{\tilde{\Psi}_{1,-}}$ as function of $\kappa$ and the anisotropy $\Delta\varepsilon$. We highlighted by the solid black curve the condition~\eqref{eq:adiabatic_cond}. Above this curve, \textit{i.e.} in the adiabatic approximation, the polarization states are circular, indicating maximal TE--TM hybridization whereas below the line, the polarization states are linear, with eigenmodes approaching the bare states.

The results of Fig.~\ref{fig:figure_4} (c) demonstrate that the paraxial approximation, inherent to the conventional Jones description of the geometric phase, does not necessarily guarantee adiabaticity. Although the adiabatic regime is asymptotically recovered at vanishingly small deflection angles for finite anisotropy, such angles may be too small for practical wavefront engineering. Instead, the validity of the adiabatic approximation is governed by the interplay between the modal dispersion and material anisotropy. Increasing the anisotropy therefore extends the adiabatic regime to larger deflection angles, providing an additional degree of freedom for geometric-phase engineering of optical cavity modes.

\section{Conclusion}
In conclusion, we established a self-consistent electromagnetic framework for identifying optical cavity eigenmodes related through synthetic gauge potentials and determine the physical conditions under which their geometric-phase description is recovered. Although our 
analytical treatment is restricted to a linear rotation of the anisotropy, this work lays the foundations for engineering more general wavefronts directly through the eigenmodes of optical cavities. Beyond cavity mode engineering, our analysis raises the question of the validity of the adiabatic approximation in conventional geometric-phase metasurfaces. In particular, our results demonstrate that the paraxial approximation alone does not guarantee adiabaticity, whose validity is instead governed by the interplay between modal dispersion, the spatial variation of the anisotropy axis, and the strength of the anisotropy. These findings provide new physical guidelines for the design of geometric-phase optical systems.

\bibliography{ref}

\end{document}



\title{Supplementary Materials - Limits of Geometric-Phase Engineering in Optical Cavities}

\author{Nicolas Kossowski}
\email{nicolas.kossowski@crhea.cnrs.fr}
\affiliation{Université Côte d'Azur, CNRS-CRHEA, Rue Bernard Gregory, Valbonne, 06650, France.}

\author{Rémi Colom}%
\affiliation{Université Côte d'Azur, CNRS-CRHEA, Rue Bernard Gregory, Valbonne, 06650, France.}
\author{Jean-Yves Duboz}%
\affiliation{Université Côte d'Azur, CNRS-CRHEA, Rue Bernard Gregory, Valbonne, 06650, France.}
\author{Patrice Genevet}%
\affiliation{Department of Physics, Colorado School of Mines, 1523 Illinois St., Golden, CO, 80401, USA. }%
\affiliation{Université Côte d'Azur, CNRS-CRHEA, Rue Bernard Gregory, Valbonne, 06650, France.}
\author{Samira Khadir}%
\affiliation{Université Côte d'Azur, CNRS-CRHEA, Rue Bernard Gregory, Valbonne, 06650, France.}%

\date{\today}

\maketitle

\tableofcontents

\section{Gauge Covariant Helmholtz Equation}\label{sec:gauge_covariant}
\subsection{Isotropic Material}
We consider an optical cavity made of an isotropic material with permittivity $\bar{\varepsilon}$. We define a global basis $(\unitv{x},\unitv{y},\unitv{z})$ associated to the \textit{laboratory frame}. The eigenmodes of the system are solutions of the source-free Helmholtz equation,
\begin{equation}
    \nabla^2\mathbf{E} + k^2\bar{\varepsilon}\mathbf{E} = 0.
\end{equation}
We define the local basis $(\unitv{u}, \unitv{v},\unitv{z})$ locally rotated by an angle $\theta(\bm{r})$ about the $z$-axis at each position $\bm{r}$ of the cavity. We call the frame attached to the local basis, the \textit{rotating frame}. Because the material is isotropic, the material has no principle axis. Consequently the permittivity remain invariant under frame transformation,
\begin{equation}
    \bar{\varepsilon} = R[\theta(\bm{R})] \bar{\varepsilon} R[\theta(\bm{R})]^\intercal,
    \label{eq:iso_permittivity}
\end{equation}
whith rotation matrix
\begin{equation}
    R[\theta(\bm{r})] = 
    \begin{bmatrix}
	\cos\theta(\bm{r}) & -\sin\theta(\bm{r}) & 0\\
	\sin\theta(\bm{r}) & \cos\theta(\bm{r}) & 0\\
	0 & 0 & 1 
    \end{bmatrix}.
    \label{eq:twisted_rotation}
\end{equation}
Using Eq.~\eqref{eq:iso_permittivity}, we can rewrite the Helmholtz equation in the rotating frame
\begin{equation}
    \tilde{\nabla}^2\tilde{\mathbf{E}} + k^2\bar{\varepsilon}\tilde{\mathbf{E}} = 0,
    \label{eq:helmholtz_rotated}
\end{equation}
where $\tilde{\mathbf{E}} = R[\theta(\bm{r})]^\intercal \mathbf{E}$ and we defined the new Laplacian operator
\begin{equation}
    \tilde{\nabla}^2 \tilde{\mathbf{E}}= R^\intercal\nabla^2[R\tilde{\mathbf{E}}].
\end{equation}
Noting $(\tilde{E}_u, \, \tilde{E}_v, \, \tilde{E}_w )$ the components of the electric field in the \textit{rotating frame}, the transformed Laplacian is expressed in terms of covariant derivatives $\nabla_\alpha$
\begin{equation}
    \tilde\nabla^2\tilde{\mathbf{E}} =
    \begin{bmatrix}
        \nabla_x^2 \tilde{E}_u + \nabla_y^2 \tilde{E}_u + \nabla_z^2 \tilde{E}_u\\
        \nabla_x^2 \tilde{E}_v + \nabla_y^2 \tilde{E}_v + \nabla_z^2 \tilde{E}_v\\
        \partial_x^2 \tilde{E}_w + \partial_y^2 \tilde{E}_w + \partial_z^2 \tilde{E}_w
    \end{bmatrix}
    \label{eq:mat_curl_prime}
\end{equation}
where we noted the covariant derivatives $\nabla_\alpha$,
\begin{equation*}
    \nabla_\alpha \tilde{E}_u = \frac{\partial \tilde{E}_u}{\partial \alpha} - \partial_\alpha\theta \tilde{E}_v
    \quad\text{and}\quad
    \nabla_\alpha \tilde{E}_v = \frac{\partial \tilde{E}_v}{\partial \alpha} + \partial_\alpha\theta \tilde{E}_u.
    \label{eq:first_covariant_derivative}
\end{equation*}
for $\alpha \in \{x,y,z\}$. The Helmholtz equation~\eqref{eq:helmholtz_rotated} transformed into two independent systems, between the in-plane components
\begin{subequations}
    \begin{empheq}[left=\empheqlbrace]{align}
        \label{eq:twisted_helmholtz_rot_sys_x}
        \nabla_x^2\tilde{E}_u + \nabla_y^2\tilde{E}_u + \nabla_z^2\tilde{E}_u + k^2 \bar{\varepsilon}\tilde{E}_u = 0,\\
        \label{eq:twisted_helmholtz_rot_sys_y}
        \nabla_x^2\tilde{E}_v + \nabla_y^2\tilde{E}_v + \nabla_z^2\tilde{E}_v + k^2 \bar{\varepsilon}\tilde{E}_v = 0,
    \end{empheq}
\end{subequations}
and the out-of-plane component of the electric field,
\begin{equation}
    \partial_x^2\tilde{E}_w + \partial_y^2\tilde{E}_w + \partial_z^2\tilde{E}_w + k^2 \tilde{E}_w = 0.
\end{equation}
The system~\eqref{eq:twisted_helmholtz_rot_sys_x}-\eqref{eq:twisted_helmholtz_rot_sys_y} is a $2\times 2$ systems of coupled equations, with coupling occurring in the expressions of the covariant derivatives. To remedy to this issue, we introduce the components $(\tilde{E}_+, \tilde{E}_-)$ written in the rotational basis $(\unitv{\sigma}_+,\unitv{\sigma}_-)$, 
\begin{equation}
    \tilde{E}_\pm = \frac{1}{\sqrt{2}} \left( \tilde{E}_u \mp i \tilde{E}_v \right)
    \label{eq:E_lin_to_circ}
\end{equation}
Thus,
\begin{equation}
    \frac{1}{\sqrt{2}} \left( \nabla_\alpha \tilde{E}_u \mp i \nabla_\alpha \tilde{E}_v\right) = \left( \frac{\partial}{\partial\alpha} \mp i\partial_\alpha\theta \right) \tilde{E}_\pm.
    \label{eq:iso_identity_pm}
\end{equation}
Introducing the pseudo-spinor $\tilde{\psi} = [\tilde{E}_+, \, \tilde{E}_-]^\intercal$, we can rewrite the system~\eqref{eq:twisted_helmholtz_rot_sys_x}-\eqref{eq:twisted_helmholtz_rot_sys_y} as
\begin{equation}
    \left[\sum_{\alpha=x,y,z}\left( \frac{\partial}{\partial \alpha} - i \partial_\alpha\theta \sigma_z \right)^2 + k^2\bar{\varepsilon} \right] \tilde{\psi} = 0.
    \label{eq:iso_twisted_gauge_helmholtz}
\end{equation}
where $\sigma_\alpha$ are the Pauli matrices, for $\alpha \in \{x,y,z\}$. We can rewrite Eq.~\eqref{eq:iso_twisted_gauge_helmholtz} in a gauge covariant form by introducing the gauge potential $\bm{A}_z$, where the subscripts $z$ emphasize that the $z$-axis is the rotation axis,
\begin{equation}
    \left[\sum_{\alpha=x,y,z} \left(\frac{\partial}{\partial \alpha} - iA_{z,\alpha}\sigma_z\right)^2 + k^2 \bar{\varepsilon} \right]\tilde{\psi} = 0
    \label{eq:gauge_helmholtz_general}
\end{equation}
If $\tilde{\psi}$ is solution of Eq.~\eqref{eq:gauge_helmholtz_general} then $e^{i\sigma_z \theta}\tilde{\psi}$ is also solution by gauge transformation $\bm{A}_z \rightarrow \bm{A}_z + \nabla\theta$. In other word, the local rotation the anisotropy the material permittivity acts as synthetic gauge potential acting of the transverse component of the electric field.

\subsection{Non-Magnetic Anisotropic Materials}
\begin{figure}[h]
    \centering
    \includegraphics{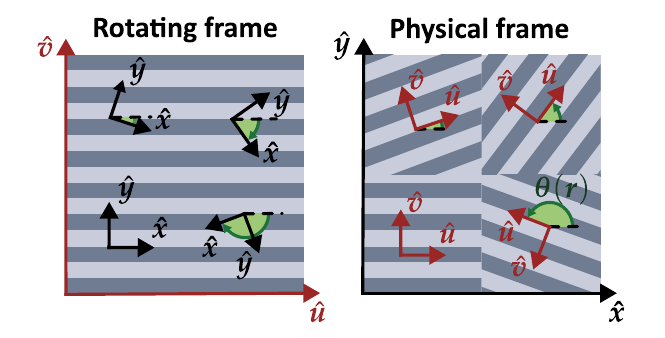}
    \caption[Schematic of the physical space]{\textbf{Physical and rotating frame representation}.}
    \label{fig:sch_rotation}
\end{figure}

In the frame of the \textit{laboratory}, associated with the global cartesian base $(\unitv{x},\unitv{y},\unitv{z})$, we introduce twisted anisotropy $\Delta\varepsilon$ on the in-plane components with principal axis locally rotated by an angle $\theta(\bm{r})$,
\begin{equation}
    R[\theta(\bm{r})]\tensor{\varepsilon}R[\theta(\bm{r})]^\intercal =
    \begin{bmatrix}
	\bar{\varepsilon} + \Delta\varepsilon \cos(2\theta) & \Delta\varepsilon \sin(2\theta) & 0\\
	\Delta\varepsilon \sin(2\theta) & \bar{\varepsilon} - \Delta\varepsilon \cos(2\theta) & 0\\
	0 & 0 & \bar{\varepsilon}
    \end{bmatrix}_{(\unitv{x}, \unitv{y},\unitv{z})}.
    \label{eq:phys_permittivity_bar}
\end{equation}
From Maxwell's equations, the Helmholtz equation in the \textit{laboratory frame}, is  
\begin{equation}
    \nabla\times\nabla\times\mathbf{E} - k^2 R\tensor{\varepsilon}R^\intercal \mathbf{E} = 0.
    \label{eq:helmholtz_phys}
\end{equation}
Following the same method as for the isotropic case, we can express the Helmholtz equation in the rotating frame in which the principal axis of the material are aligned with the local basis $(\unitv{u}, \unitv{v},\unitv{w})$,
\begin{equation}
    \tilde{\nabla}\times\tilde{\nabla}\times\tilde{\mathbf{E}} - k^2 \tensor{\varepsilon} \tilde{\mathbf{E}} = 0.
    \label{eq:helmholtz_rot}
\end{equation}
Using the identity,
\begin{equation}
    \tilde{\nabla}\times\tilde{\nabla}\times\tilde{\mathbf{E}} = \tilde{\nabla}(\tilde{\nabla}\cdot\tilde{\mathbf{E}}) - \tilde{\nabla}^2 \tilde{\mathbf{E}},
    \label{eq:rot_rot}
\end{equation}
leads to
\begin{equation}
    \tilde{\nabla}^2 \tilde{\mathbf{E}} + k^2 \tensor{\varepsilon} \tilde{\mathbf{E}} = \tilde{\nabla}(\tilde{\nabla}\cdot\mathbf{E}).
    \label{eq:aniso_helmholtz_divE}
\end{equation}
Compare to the isotropic case, where $\tilde{\nabla}\cdot\tilde{\mathbf{E}} = 0$, for anisotropic systems the left-hand-side of Eq.~\eqref{eq:aniso_helmholtz_divE} is generally non-zero. We project Eq.~\eqref{eq:aniso_helmholtz_divE} onto the $(u,v)$-plane, yielding
\begin{equation}
    \tilde{\nabla}^2 \tilde{\mathbf{E}}_\parallel + k^2 \tensor{\varepsilon}_\parallel \tilde{\mathbf{E}}_\parallel = \tilde{\nabla}_\parallel(\tilde{\nabla}\cdot\tilde{\mathbf{E}}),
\end{equation}
where $\tensor{\varepsilon}_\parallel = \bar{\varepsilon} + \Delta\varepsilon\sigma_z$ is the in-plane permittivity tensor expressed in rotating frame. From Maxwell's equation we have $\tilde{\nabla}\cdot\tilde{\mathbf{D}} = 0$ thus,
\begin{equation}
    \tilde{\nabla}\cdot\tilde{\mathbf{D}} = \tilde{\nabla}_\parallel \cdot \left[ \tensor{\varepsilon}_\parallel \tilde{\mathbf{E}}_\parallel \right] + \bar{\varepsilon} \frac{\partial \tilde{E}_w}{\partial z}
\end{equation}
Using the expression of the in-plane permittivity tensor, we obtain the expression of the divergence of the electric field,
\begin{equation}
    \tilde{\nabla}\cdot\tilde{\mathbf{E}} = -\frac{\Delta\varepsilon}{\bar{\varepsilon}} \tilde{\nabla}_\parallel\cdot(\sigma_z \tilde{\mathbf{E}}_\parallel)
\end{equation}
Substituting this expression into the in-plane Helmholtz equation yields
\begin{equation}
    \left[\tilde{\nabla}^2  + k^2 \bar{\varepsilon} + k^2\Delta\varepsilon \sigma_z\right]  \tilde{\mathbf{E}}_\parallel = -\frac{\Delta\varepsilon}{\bar{\varepsilon}} \tilde{\nabla}_\parallel\left[\tilde{\nabla}_\parallel\cdot(\sigma_z \tilde{\mathbf{E}}_\parallel)\right]
    \label{eq:aniso_helmholtz_exact}
\end{equation}
The transformed operator is given $\tilde{\nabla}_\parallel \cdot \tilde{\mathbf{F}}_\parallel= \nabla_\parallel (R_\parallel \tilde{\mathbf{F}}_\parallel)$, with $R_\parallel$ the in-plane rotation and $\tilde{\mathbf{F}}_\parallel = \sigma_z \tilde{\mathbf{E}}_\parallel$. It is expressed in terms of in-plane components $(\tilde{F}_u, \tilde{F}_v)$,
\begin{equation}
    \tilde{\nabla}_\parallel\cdot\tilde{\mathbf{F}}_\parallel = \cos\theta (\nabla_x \tilde{F}_u + \nabla_y \tilde{F}_v)  + \sin\theta (\nabla_y \tilde{F}_u - \nabla_x \tilde{F}_v).
    \label{eq:div_F_tilde}
\end{equation}
Since we want, later, to express this term in terms of pseudo-spin $\tilde{\psi}$, we directly express Eq.~\eqref{eq:div_F_tilde} in the rotational basis $(\unitv{\sigma}_+, \unitv{\sigma}_-)$. Decomposing the sinus and cosinus in complex exponential and posing $\tilde{G}_u = \nabla_x \tilde{F}_u + \nabla_y \tilde{F}_v$ and $\tilde{G}_v = \nabla_y \tilde{F}_u - \nabla_x \tilde{F}_v$,
\begin{equation}
    \tilde{\nabla}_\parallel\cdot\tilde{\mathbf{F}}_\parallel = \frac{1}{2} \left[ e^{i\theta} (\tilde{G}_u - i \tilde{G}_v) + e^{-i\theta} (\tilde{G}_u + i \tilde{G}_v)\right].
    \label{eq:div_F_tilde_2}
\end{equation}
The gradient in Eq.~\eqref{eq:div_F_tilde_2} is defined by $\tilde{\nabla}_\parallel f = R_\parallel^\intercal \nabla_\parallel f$. The partial derivatives with regards to $\alpha = x,y$ are then
\begin{equation}
    \partial_\alpha (\tilde{\nabla}_\parallel\cdot\tilde{\mathbf{F}}_\parallel) =
        \frac{1}{2} \left[e^{i\theta} (\partial_\alpha + i \partial_\alpha\theta )(G_u - iG_v) + e^{-i\theta} (\partial_\alpha - i \partial_\alpha \theta )(G_u+iG_v) \right]
\end{equation}
Introducing the notations,
\begin{equation}
    \nabla_{\alpha, \pm} = \partial_\alpha \pm i\partial_\alpha\theta,
\end{equation}
the components of the gradient, in the rotational basis, are then
\begin{subequations}
    \begin{empheq}[left=\empheqlbrace]{align}
	\frac{1}{\sqrt{2}}e^{i\theta}(\partial_x - i\partial_y) (\tilde{\nabla}_\parallel\cdot\tilde{\mathbf{F}}_\parallel) &=
        \frac{1}{2\sqrt{2}} \left[e^{2i\theta} (\nabla_{x,+}-i\nabla_{y,+})(G_u - iG_v) + (\nabla_{x,-}-i\nabla_{y,-})(G_u+iG_v) \right],\\
	\frac{1}{\sqrt{2}}e^{-i\theta}(\partial_x + i\partial_y) (\tilde{\nabla}_\parallel\cdot\tilde{\mathbf{F}}_\parallel) &=
        \frac{1}{2\sqrt{2}} \left[(\nabla_{x,+}+i\nabla_{y,+})(G_u - iG_v) + e^{-2i\theta} (\nabla_{x,-}+i\nabla_{y,-})(G_u+iG_v) \right],
    \end{empheq}
\end{subequations}
The terms in parenthesis can be expressed, using the identity~\eqref{eq:iso_identity_pm}, by
\begin{equation}
    \frac{1}{\sqrt{2}}(\tilde{G}_u - i \tilde{G}_v) = (\nabla_{x,+} - i \nabla_{y,+}) \tilde{F}_- ,
    \quad\text{and}\quad
    \frac{1}{\sqrt{2}}(\tilde{G}_u + i \tilde{G}_v) = (\nabla_{x,-} + i \nabla_{y,-}) \tilde{F}_+,
\end{equation}
with $\tilde{F}_\pm = \frac{1}{\sqrt{2}}(\tilde{F}_u \mp i\tilde{F}_v)$. Thus the gradient can be expressed in matrix form 
\begin{equation}
    \tilde{\nabla}_\parallel\left[\tilde{\nabla}_\parallel\cdot\tilde{\mathbf{F}}_\parallel\right] = \frac{1}{2}
    D(\theta)
    \begin{bmatrix}
        \tilde{F}_+\\
        \tilde{F}_-
    \end{bmatrix}
\end{equation}
where
\begin{equation}
    D(\theta) = 
    \begin{bmatrix}
         \nabla_{x,-}^2 + \nabla_{y,-}^2 & e^{2i\theta} (\nabla_{x,+} - i \nabla_{y,+})^2 \\
        e^{-2i\theta} (\nabla_{x,-} + i \nabla_{y,-})^2 & \nabla_{x,+}^2 + \nabla_{y,+}^2
    \end{bmatrix}.
    \label{eq:aniso_D}
\end{equation}
 We notice that $\tilde{F}_\pm = \tilde{E}_\mp$, which leads to the final equation in the rotating frame and expressed in the rotational basis,
 \begin{equation}
    \left[\sum_{\alpha=x,y,z}\left( \frac{\partial}{\partial \alpha} - i \partial_\alpha\theta \sigma_z \right)^2 + k^2\bar{\varepsilon} + k^2 \Delta\varepsilon \sigma_x\right] \tilde{\psi} = -\frac{\Delta\varepsilon}{2\bar{\varepsilon}} D(\theta) \sigma_x \tilde{\psi},
    \label{eq:aniso_twisted_gauge_helmholtz}
\end{equation}
Compare to Eq.~\eqref{eq:iso_twisted_gauge_helmholtz}, Eq.~\eqref{eq:aniso_twisted_gauge_helmholtz} contains an additional term 
\begin{equation}
    V_{\text{aniso}} = k^2\Delta\varepsilon \left(1 + \frac{D(\theta)}{2k^2 \bar{\varepsilon}}\right)\sigma_x
\end{equation}
which accounts for the coupling of the two spin components by the anisotropy, via the Pauli matrix $\sigma_x$, and the non-zero divergence of the electric field, via the term $D(\theta)$. Taking a closer look at Eq.~\eqref{eq:aniso_D}, we can observe that
\begin{equation}
    D(\theta) = \exp(i\theta\sigma_z) D(0) \exp(-i\theta\sigma_z),
\end{equation}
meaning that this term transforms gauged covariantly under the gauge transformation $\bm{A}_z \rightarrow \bm{A}_z + \nabla\theta$. Nevertheless, since the Pauli matrices $\sigma_x$ and $\sigma_z$ do not commute, the physically twisted and untwisted anisotropic systems are not unitarily connected by a gauge transformation, meaning that their eigenfrequencies and eigenmodes may differ.

\section{Modes of the Isotropic Slab}\label{sec:iso_slab}
The system under consideration is a slab with thickness $h$, and permittivity $\bar{\varepsilon}$ represented in Fig.~\ref{m-fig:figure_3}. We identify by the subscripts $b$, $s$ and $p$ the three domains of space delimited by the slab, \textit{i.e.} the substrate, the slab and the superstrate respectively. We introduce the step function $\Omega(z)$ which is $1$ inside the slab, and $0$ everywhere else. The Helmholtz equation, in the laboratory frame, is
\begin{equation}
    \left[ \frac{\partial^2 }{\partial x^2} + \frac{\partial^2 }{\partial z^2} + \frac{\omega^2}{c^2} \Omega(z) (\bar{\varepsilon}-1) \right] \psi(\bm{r}) = -\frac{\omega^2}{c^2} \psi(\bm{r}),
    \label{eq:iso_helmholtz_unrotated}
\end{equation}
The well-known solutions can be separated between the transverse electric (TE) and transverse magnetic (TM) modes. The dispersion of these modes are given by two independent transcendental equations which can be solved numerically. In the laboratory frame, the dispersion curves $\omega_p(k_x,k_z)$ of the TE and TM modes form two separated parabolas except at $\Gamma$-point, where the eigenfrequency is twice degenerated and given by
\begin{equation}
    \omega = \frac{\pi c}{\bar{n} h} M + i \frac{c}{\bar{n} h} \ln(r),
    \label{eq:omega_p}
\end{equation}
with $\bar{n} = \sqrt{\bar{\varepsilon}}$ the average effective indices of the slab, $r$ the reflection coefficient $r = (\bar{n} - 1) / (\bar{n} + 1)$, and $M$ the Fabry-Perot mode index. In the following, we assume we work only close to a single Fabry-Perot mode, \textit{i.e.} M is fixed.

Now, considering the introduction of linear gauge $\theta=\kappa x$, according to Eq.~\eqref{eq:helmholtz_rot}, the gauge covariant Helmholtz equation of the system becomes 
\begin{equation}
    \left[ \left(\frac{\partial }{\partial x} - i\kappa\sigma_z\right)^2 + \frac{\partial^2 }{\partial z^2} + \frac{\omega^2}{c^2} \Omega(z) (\bar{\varepsilon}-1) \right] \tilde{\psi}(\bm{r}) = -\frac{\omega^2}{c^2} \tilde{\psi}(\bm{r}),
    \label{eq:iso_helmholtz}
\end{equation}
with solutions given by $\tilde{\psi}(\bm{r}) = e^{i\kappa x\sigma_z} \psi(\bm{r})$. Since the slab is isotropic, the local rotation of the permittivity axis is a pure gauge, because the system is physically unchanged. Only the description of the system is modified. In the rotating frame, it is clear from Eq.~\eqref{eq:iso_helmholtz}, that the dispersion $\tilde{\omega}_p(k_x,k_z)$ of the $M$-Fabry-Perot modes changes to
\begin{equation}
    \omega_p = \omega_p(k_x, k_z) = \tilde{\omega}_{p,\pm}(k_x \pm \kappa, k_z),
    \label{eq:dispersion}
\end{equation}
The dispersion $\tilde{\omega}_{p,+}(k_x,k_z)$ and $\tilde{\omega}_{p,-}(k_x, k_z)$ form two parabolas centered respectively at $-\kappa$ and $\kappa$ associated each with a different spin. Both parabolas intersect at $k_x = 0$ with frequency $\omega(\kappa)$. This is a consequence of the symmetry $\varepsilon(x) = \varepsilon(-x)$ and reciprocity which imposes the dispersion to be even in $k_x$, \textit{i.e.} $\omega(k_x,k_z)  = \omega(-k_x, k_z)$. 

\subsection{Transverse Electric Modes}
For transverse electric modes,
\begin{equation}
    \mathbf{E}_{e,k_x}(z) = E_{e,k_x,y}(z) e^{ik_x x} \unitv{y} 
    \quad\text{and}\quad
    \mathbf{H}_{e,k_x}(z) = H_{e,k_x,x}(z) e^{ik_x x} \unitv{x} + H_{e,k_x,z}(z) e^{ik_x x} \unitv{z},
\end{equation}
Applying the continuity conditions for the tangential electric and magnetic field components at the two interfaces yields the following homogeneous system,
\begin{equation}
    M_e 
    \begin{bmatrix}
	A_e \\ B_e \\ C_e \\ D_e
    \end{bmatrix}
    =0, 
    \quad\text{with}\quad
    M_e = 
    \begin{bmatrix}
	1 & -e^{ik_{s,z}h} & -e^{-ik_{s,z}h} & 0\\
	k_{p,z} & -k_{s,z}e^{ik_{s,z}h} & k_{s,z}e^{-ik_{s,z}h} & 0\\
	0 & 1 & 1 & -1\\
	0 & k_{s,z} & -k_{s,z} & k_{b,z}
    \end{bmatrix}
    \label{eq:transcendental_TE}
\end{equation}
The eigenfrequencies of the transverse modes are solutions of the transcendental equation $\det M_e = 0$, which we can numerically determine with python package CCOMP \cite{zouros_ccomp_2018}. The amplitudes are given by
\begin{equation}
    B_e = r C_e,\quad
    D_e = (1+r) C_e \quad
    A_e = (r e^{ik_{s,z}h} + e^{-ik_{s,z}h}) C_e,
    \quad\text{and}\quad
    r = \frac{k_{s,z} - k_{b,z}}{k_{s,z} + k_{b,z}}.
    \label{eq:iso_amplitude_te}
\end{equation}
It follows that components of the electric fields are 
\begin{equation}
    E_{e,k_x,y}(z) = 
    \left\lbrace
    \begin{aligned}
	A_e& e^{ ik_{z,p} (z-h)} \quad&\text{for}\quad z > h \\
	B_e& e^{ ik_{z,s} z} + C_{e,k_x} e^{-ik_{z,s} z} \quad&\text{for}\quad h > z > 0 \\
	D_e& e^{-ik_{z,b} z} \quad&\text{for}\quad z < 0
    \end{aligned}
    \right. .
    \label{eq:iso_electric_field_te}
\end{equation}
The components of the magnetic fields are 
\begin{equation}
    H_{e,k_x,x}(z) = 
    \left\lbrace
    \begin{aligned}
    - \frac{k_{z,p}}{\omega\mu_0}&  A_e e^{ik_{z,p} (z-h)]} \quad&\text{for}\quad z > h \\
    - \frac{k_{z,s}}{\omega\mu_0}&  \left[B_e e^{ik_{z,s} z} - C_e e^{-i k_{z,s} z} \right] \quad&\text{for}\quad h > z > 0 \\
    \frac{k_{z,b}}{\omega \mu_0}& D_e e^{-ik_{z,b} z} \quad&\text{for}\quad z < 0
    \end{aligned}
    \right. ,
    \label{eq:iso_magnetic_field_te_x}
\end{equation}
and
\begin{equation}
    H_{e,k_x,z}(z) = 
    \left\lbrace
    \begin{aligned}
    \frac{k_x}{\omega\mu_0}&  A_e e^{ik_{z,p} (z-h)]} \quad&\text{for}\quad z > h \\
    \frac{k_x}{\omega\mu_0}&  \left[B_e e^{ik_{z,s} z} + C_e e^{-i k_{z,s} z} \right] \quad&\text{for}\quad h > z > 0 \\
    \frac{k_x}{\omega \mu_0}& D_e e^{-ik_{z,b} z} \quad&\text{for}\quad z < 0
    \end{aligned}
    \right. ,
    \label{eq:iso_magnetic_field_te_z}
\end{equation}
Written in the basis of circular polarization, the transverse electric is expressed as
\begin{subequations}
    \begin{empheq}[left=\empheqlbrace]{align}
	\mathbf{E}_{e,k_x}(z) &= \frac{i}{\sqrt{2}} E_{e,k_x,y}(z) e^{ik_x x} (-\unitv{\sigma}_+ + \unitv{\sigma}_-),\\
	\mathbf{H}_{e,k_x}(z) &= \frac{1}{\sqrt{2}} H_{e,k_x,x}(z) e^{ik_x x} ( \unitv{\sigma}_+ + \unitv{\sigma}_-) + H_{e,k_x,z}(z) e^{ik_x x} \unitv{z},
    \end{empheq}
\end{subequations}
Owing to the reflection symmetry of the isotropic slab, \textit{i.e.} $\varepsilon(x,z) = \varepsilon(-x,z)$, we obtain by changing $x \rightarrow -x$,
\begin{equation}
    E_{e,-k_x,y} = E_{e,k_x,y}, \quad
    H_{e,-k_x,x} = H_{e,k_x,x}, \quad \text{and}\quad
    H_{e,-k_x,z} = -H_{e,k_x,z}.
    \label{eq:iso_te_kx_m_kx}
\end{equation}

\subsection{Transverse Magnetic Modes}
For the transverse magnetic modes given by
\begin{equation}
    \mathbf{E}_{h,k_x}(x,z) = E_{h,k_x,x}(z) e^{ik_x x} \unitv{x} + E_{h,k_x,z}(z) e^{ik_x x} \unitv{z},
    \quad\text{and}\quad
    \mathbf{H}_{h,k_x}(x,z) = H_{h,k_x,y}(z) e^{ik_x x} \unitv{y}.
\end{equation}
The Helmholtz equation~\eqref{eq:iso_helmholtz_unrotated} becomes
\begin{equation}
    \begin{bmatrix}
	1 & -e^{ik_{s,z}h} & -e^{-ik_{s,z}h} & 0\\
	\bar{\varepsilon}k_{p,z} & -k_{s,z}e^{ik_{s,z}h} & k_{s,z}e^{-ik_{s,z}h} & 0\\
	0 & 1 & 1 & -1\\
	0 & k_{s,z} & -k_{s,z} & \bar{\varepsilon}k_{b,z}
    \end{bmatrix}
    \begin{bmatrix}
	A_h \\ B_h \\ C_h \\ D_h
    \end{bmatrix}
    =0, 
    \label{eq:transcendental_TM}
\end{equation}
with 
\begin{equation}
    B_h = r C_h,\quad
    D_h = (1+r) C_h, \quad
    A_h = (re^{ik_{s,z} h} + e^{-ik_{s,z}h})C_h,
    \quad\text{and}\quad
    r = \frac{k_{s,z} - \bar{\varepsilon} k_{b,z}}{k_{s,z} + \bar{\varepsilon} k_{b,z}}
    \label{eq:iso_amplitude_tm}
\end{equation}
The component of the magnetic field is given by
\begin{equation}
    H_{h,k_x,y}(z) = 
    \left\lbrace
    \begin{aligned}
	&A_h e^{ik_{z,p} (z-h)]} \quad&\text{for}\quad z > h \\
	&B_h e^{ik_{z,s} z} + C_{h,k_x} e^{-i k_{z,s} z} \quad&\text{for}\quad h > z > 0 \\
	&D_h e^{-ik_{z,b} z} \quad&\text{for}\quad z < 0
    \end{aligned}
    \right. ,
    \label{eq:iso_magnetic_field_te_y}
\end{equation}
The component $E_{h,k_x,x}$ is given by
\begin{equation}
    E_{h,k_x,x}(z) = 
    \left\lbrace
    \begin{aligned}
	&\frac{k_{z,p}}{\omega\varepsilon_0} A_h e^{ik_{z,p} (z-h)} \quad&\text{for}\quad z > h \\
	&\frac{k_{z,s}}{\omega\varepsilon_0\bar{\varepsilon}} [B_h e^{ik_{z,s} z} - C_h e^{-ik_{z,s} z}] \quad&\text{for}\quad h > z > 0 \\
	&-\frac{k_{z,b}}{\omega\varepsilon_0} D_h e^{-ik_{z,b} z} \quad&\text{for}\quad z < 0
    \end{aligned}
    \right. .
    \label{eq:iso_electric_field_tm_x}
\end{equation}
and
\begin{equation}
    E_{h,k_x,z}(z) = 
    \left\lbrace
    \begin{aligned}
	&-\frac{k_x}{\omega\varepsilon_0} A_h e^{ik_{z,p} (z-h)} \quad&\text{for}\quad z > h \\
	&-\frac{k_x}{\omega\varepsilon_0\bar{\varepsilon}} [B_h e^{ik_{z,s} z} + C_h e^{-ik_{z,s} z}] \quad&\text{for}\quad h > z > 0 \\
	&-\frac{k_x}{\omega\varepsilon_0} D_h e^{-ik_{z,b} z} \quad&\text{for}\quad z < 0
    \end{aligned}
    \right. .
    \label{eq:iso_electric_field_tm_z}
\end{equation}
Similarly, we also have
\begin{equation}
    H_{h,-k_x,y} = H_{h,k_x,y}, \quad
    E_{h,-k_x,x} = E_{h,k_x,x}, \quad \text{and}\quad
    E_{h,-k_x,z} = -E_{h,k_x,z}.
    \label{eq:iso_tm_kx_m_kx}
\end{equation}
So in the base of circular polarizations,
\begin{subequations}
    \begin{empheq}[left=\empheqlbrace]{align}
	\mathbf{E}_{h,k_x} &= \frac{1}{\sqrt{2}} E_{h,k_x,x}(z) e^{ik_x x} ( \unitv{\sigma}_+ + \unitv{\sigma}_-) + E_{h,k_x,z}(z) e^{ik_x x} \unitv{z}, \\
	\mathbf{H}_{h,k_x} &= \frac{i}{\sqrt{2}} H_{h,k_x,y}(z) e^{ik_x x} (-\unitv{\sigma}_+ + \unitv{\sigma}_-).
    \end{empheq}
\end{subequations}

\section{Treatment of a Metadeflector with Perturbation Theory}\label{sec:perturbation_theory}
We consider a two-dimensional twisted anisotropic slab, whose permittivity axis are linearly rotating with $x$,
\begin{equation}
    \theta(x) = \kappa x
    \label{eq:defl_theta}
\end{equation}
Because, according to Eq.~\eqref{eq:phys_permittivity_bar}, the permittivity tensor is periodic under half-turn of the local basis $(\unitv{u},\unitv{v},\unitv{w})$, we pose $\tilde{\Lambda} = \frac{\pi}{\kappa}$ the period of rotation of the permittivity.

The Helmholtz equation of the twisted anisotropic slab is
\begin{equation}
    \nabla\times\nabla\times\mathbf{E} = \frac{\omega^2}{c^2} \left[ \bar{\varepsilon} + \Delta\varepsilon R(\theta)TR^\intercal(\theta)\right]\mathbf{E},
    \label{eq:defl_helmholtz_rot}
\end{equation}
with $\Delta\varepsilon R(\theta)TR^\intercal(\theta)$ the anisotropic tensor.
Introducing the effective Hamiltonian associated to the Helmholtz operator of the isotropic slab
\begin{equation}
    H_0 = \frac{\partial^2}{\partial x^2} + \frac{\partial^2}{\partial z^2} + \frac{\omega^2}{c^2}(\bar{\varepsilon}-1)\Omega(z),
    \label{eq:pertu_H_0}
\end{equation}
and operator of the twisted anisotropy perturbation,
\begin{equation}
    \Delta\varepsilon \delta H = \frac{\omega^2}{c^2} \Delta\varepsilon \Omega(z) \cos(2\kappa x)\sigma_x + \frac{\omega^2}{c^2} \Delta\varepsilon \Omega(z) \sin(2\kappa x) \sigma_y,
    \label{eq:pertu_H_1}
\end{equation}
the eigen-equation of the system is
\begin{equation}
        (H_0 + \Delta\varepsilon \delta H)\ket{\tilde{\psi}} = \tilde{E} \ket{\tilde{\psi}},
\end{equation}
with $\tilde{E} = -\frac{\omega^2}{c^2}$ the eigenvalue.

We look for modes located at $k_x = \kappa$. Due to the rotation of the anisotropy, we can distinguish three types of coupling. Firstly, the perturbation will couple modes propagating with $\kappa$ and $-\kappa$ transverse wavevectors, thus we need to take into accounts modes located at $\kappa$ but also modes located at $-\kappa$ which share the same eigenvalue. Secondly, the perturbations may also couples TE and TM modes. As we will see, this is a necessary conditions for appearance of the elliptical polarization of the mode. Finally, depending on the value of $\kappa$, higher diffractive orders may also be coupled by the perturbation. In the following, we detail those three cases separately. 

\subsection{Inner Product and Normalization}
Fundamentally, the eigenmodes of the twisted anisotropic and isotropic slabs are \textit{quasinormal modes} since they may radiate to the background. We denote these modes by $\Psi_{p,k_x}$, and use capital $\Psi$ to distinguish them from the spin representation $\psi$.

To apply perturbation theory, we define an inner product
\begin{equation}
    \braket{\Psi_{p,k_x} | \Psi_{q,k_x}} = \int_V \varepsilon(\bm{r}) \varepsilon_0 \mathbf{E}_{p,-k_x} \cdot \mathbf{E}_{q,k_x} d^3 \bm{r}
    \label{eq:inner_product}
\end{equation}
where $\Psi_{p,k_x}$ is a $p$-th quasinormal modes with Bloch wavevector $k_x$. The volume of integration correspond to a unit cell with periodicity $\tilde{\Lambda}$. For periodic system the adjoint of the mode is given by the mode propagating with opposite Bloch wavevector. We can easily verify that the transverse electric and transverse magnetic modes of the isotropic unrotated slab, satisfy for any $p,q \in \{e,h\}$ and $n,m$ integers
\begin{equation}
    \braket{\Psi_{p,k_x+2m\kappa}|\Psi_{q,k_x+2n\kappa}} = \delta_{p,q}\delta_{m,n}
    \label{eq:orthogonality_te_tm}
\end{equation}
assuming the modes have been normalized considering a perfectly matched layer regularize their divergence at infinity.

\subsection{Weak Anisotropy - Case with TE and TM well separated}
In this case we consider, the TE and TM modes at $\kappa$ are well separated such that they do not couple. We can treat both TE and TM modes separately using a first order degenerated perturbative theory following standard methodology \cite{cohen-tannoudji_quantum_1991}. In the following, we treat the TE case.

By perturbation theory at the first order, we obtain the system of equation to solve
\begin{subequations}
    \begin{empheq}[left=\empheqlbrace]{align}
	\label{eq:first_sys_0}
	\left(H^{(0)} - E^{(0)}\right) \ket{\Psi^{(0)}} &= 0\\	
	\label{eq:first_sys_1}
	\left(H^{(0)} - E^{(0)}\right) \ket{\Psi^{(1)}} &= \left(E^{(1)} - H^{(1)}\right)\ket{\Psi^{(0)}},
    \end{empheq}
\end{subequations}
where $H^{(0)} = H_0$ and $H^{(1)} = \delta H$ and $E^{(0)} = - \frac{\omega_e^2}{c^2}$. Since $\omega_e(\kappa) = \omega_e(-\kappa)$, then we obtain two orthogonal subspaces of dimensions $2$ associated with the eigenvalue $E^{(0)}$ and the eigenvectors $\ket{\Psi_{e,0}}$ and $\ket{\Psi_{e,-1}}$. For that we consider for the zeroth perturbative order 
\begin{equation}
    \ket{\Psi_e^{(0)}} = a_{e,0}^{(0)}\ket{\Psi_{e,0}} + a_{e,-1}^{(0)}\ket{\Psi_{e,-1}},
    \label{eq:first_psi_0}
\end{equation}
and for the first perturbative order, 
\begin{equation}
    \ket{\Psi_e^{(1)}} = a_{e,0}^{(1)}\ket{\Psi_{e,0}} + a_{e,-1}^{(1)}\ket{\Psi_{e,-1}}
    \label{eq:first_psi_1}
\end{equation}
We insert Eq.\eqref{eq:first_psi_0} and Eq.~\eqref{eq:first_psi_1} into Eq.~\eqref{eq:first_sys_1}, and projecting along $\ket{\Psi_{e,0}}$ and $\ket{\Psi_{e,-1}}$ respectively, we obtain the system of equation
\begin{subequations}
    \begin{empheq}[left=\empheqlbrace]{align}
	E^{(1)} a_{e,0}^{(0)} &= a_{e,0}^{(0)} \braket{\Psi_{e,0}|H^{(1)}|\Psi_{e,0}} + a_{e,-1}^{(0)} \braket{\Psi_{e,0}|H^{(1)}|\Psi_{e,-1}}\\
	E^{(1)} a_{e,-1}^{(0)} &= a_{e,0}^{(0)} \braket{\Psi_{e,-1}|H^{(1)}|\Psi_{e,0}} + a_{e,-1}^{(0)} \braket{\Psi_{e,-1}|H^{(1)}|\Psi_{e,-1}}
    \end{empheq}
\end{subequations}
This is a $2\times 2$ eigensystem with $E^{(1)}$ the eigenvalue associated with the eigenvector $\bm{a}^{(0)} = \left[ a_{e,0}^{(0)} \, a_{e,-1}^{(0)} \right]^\intercal$,
\begin{equation}
    E^{(1)} \bm{a}_e^{(0)} = C\bm{a}_e^{(0)}
    \label{eq:first_eig_sys}
\end{equation}
with $C$ the coupling matrix,
\begin{equation}
    C =
    \begin{bmatrix}
	c_{ee,00} & c_{ee,0-1}\\
	c_{ee,-10} & c_{ee,-1-1}
    \end{bmatrix}
    \quad\text{and}\quad
    c_{pq,mn} = \braket{\Psi_{p,m}|H^{(1)}|\Psi_{q,n}}.
    \label{eq:first_C_matrix}
\end{equation}
According to the selection rules in Appendix~\ref{sec:selection_rules}, the coupling components satisfy $c_{ee} = c_{ee,-10} = c_{ee,0-1}$ and $c_{ee, 00} = c_{ee, -1-1} =0$, such that the coupling matrix $C$ is trivially given by 
\begin{equation}
    C =
    \begin{bmatrix}
	0 & c_{ee}\\
	c_{ee} & 0
    \end{bmatrix}.
    \label{eq:first_C_p0}
\end{equation}
Posing $c_{ee} = - \frac{\omega_e^2(\kappa)}{2c^2}\Gamma_{ee}$, the eigenvalues of the coupling matrix are trivially given by
\begin{equation}
    E^{(1)} = \mp \frac{\omega_e^2(\kappa)}{2c^2}\Gamma_{ee}
    \quad\text{with}\quad
    \Gamma_{ee} = \frac{L_y \tilde{\Lambda}\varepsilon_0}{N} \int_0^h E_{e,\kappa,y}^2dz,
\end{equation}
Therefore, the eigenfrequencies of the perturbed systems are given by
\begin{equation}
    -\frac{\tilde{\omega}^2}{c^2} = -\frac{\omega_e^2}{c^2} \mp \frac{\Delta\varepsilon}{2} \frac{\omega_e^2(\kappa)}{c^2}\Gamma_{ee}
\end{equation}
and the eigenvectors
\begin{equation}
    \bm{a}_{e}^{(0)} = \frac{1}{\sqrt{2}}
    \begin{bmatrix}
	1 \\ \pm1	
    \end{bmatrix}.
\end{equation}
Thus, the modes located at $\kappa$ are expressed as
\begin{equation}
    \ket{\Psi_{\pm}^{(0)}} = \frac{1}{\sqrt{2}} \left( \ket{\Psi_{e,0}} \pm \ket{\Psi_{e,-1}} \right)
    \quad\text{and}\quad
    \tilde{\omega}_\pm = \omega_e \sqrt{ 1 \pm \frac{\Delta\varepsilon}{2} \Gamma_{ee}}.
    \label{eq:first_omega_p}
\end{equation}
The eigenmodes are two standing waves that are the superposition of counter-propagating waves with transverse wavevector $\pm\kappa$. However, as it can be noted, since the TE and TM modes do not couple, the polarization of mode remains the same as the initial mode, \textit{i.e.} linearly polarized. In consequence, if we want to control the modes with local rotation of the permittivity, we need to have an anisotropy such that at least the TE and TM modes can couple. 

\subsection{TE--TM Hybridization: Four-Mode Approximation}
We consider that the perturbation is of the same order of magnitude as the energy splitting between the TE and TM modes, leading to mixing between the TE and TM modes. Consequently, the subspaces associated with the TE and TM modes, cannot be taken separately as in previous section. We take the TE and TM modes with transverse wavevectors $\pm\kappa$, as the base of our space of solution. They are the so-called \textit{bare} states, 
\begin{equation}
    \ket{\Psi^{(n)}} = \sum_{p,m} a_{p,m}^{(n)} \ket{\Psi_{p,m}}.
    \label{eq:first_psi_te_tm}
\end{equation}
Additionally, since the difference of eigenvalues $\abs{E_e - E_h}$, is of the same order of magnitude as the perturbation, we can treat it as an additional perturbation of the system at the first order. The operator becomes
\begin{equation}
    H^{(0)} + \Delta\varepsilon H^{(1)} = H_e + \Delta\varepsilon \delta H + (E_{h,0}-E_{e,0})\Pi_h
    \label{eq:first_effect_hamil}
\end{equation}
with $H_e$ operator associated to the transverse electric modes of the isotropic slab and $\Pi_h$ the projection onto the subspace generated by TM modes. Now we can apply perturbation theory at the first order on this $4\times 4$ system which is $4$ times degenerated, with
\begin{equation}
    H^{(0)} = H_e
    \quad\text{and}\quad
    H^{(1)} = \delta H + \frac{\Delta E_{eh}}{\Delta\varepsilon}\Pi_h,
    \label{eq:first_operator}
\end{equation}
with $\Delta E_{eh} = E_h - E_e = -\frac{\omega_h^2 - \omega_e^2}{c^2}$. Following, first order perturbative theory in the degenerate case, we have straightforwardly that the eigenvalues $E^{1}$ are solution of the eigen-system, 
\begin{equation}
    E^{(1)} \bm{a}^{(0)} = C \bm{a}^{(0)}
    \label{first_E_1}
\end{equation}
with the coupling matrix C given by
\begin{equation}
    C = C_{0} + \frac{\Delta E_{eh}}{\Delta\varepsilon} \diag[0,0,1,1]
    \label{eq:first_C_matrix_2}
\end{equation}
The matrix $C_0$ is given by the selection rules~\ref{sec:selection_rules},
\begin{equation*}
    C_0 = 
    \begin{bmatrix}
	0 & c_{ee} & 0 & -c_{eh}\\
	c_{ee} & 0 & c_{eh} & 0\\
	0 & -c_{eh} & 0 & c_{hh}\\
	c_{eh} & 0 & c_{hh} & 0 
    \end{bmatrix}
    =
    \begin{bmatrix}
	C_{ee} & C_{eh} \\
	C_{eh} & C_{hh}
    \end{bmatrix}
\end{equation*}
The matrix $C_{pp}$ are the coupling matrix in the unrotated case. If the rotation is null, then the $C_{eh} = C_{he} = 0$ and the system can be decoupled between TE modes and TM modes as treated previously. The coupling coefficients are given by
\begin{equation}
    c_{ee} = -\frac{1}{2} \frac{\omega_e^2(\kappa)}{c^2} \Gamma_{ee},
    \quad
    c_{hh} = \frac{1}{2} \frac{\omega_e^2(\kappa)}{c^2} \Gamma_{hh},
    \quad\text{and}\quad
    c_{eh} = \frac{i}{2} \frac{\omega_e^2(\kappa)}{c^2} \Gamma_{eh},
    \label{eq:first_cpq}
\end{equation}
with
\begin{equation}
    \Gamma_{ee} = \frac{L_y \tilde{\Lambda}\varepsilon_0}{N} \int_0^h E_{e,\kappa,y}^2dz,
    \quad
    \Gamma_{hh} = \frac{L_y \tilde{\Lambda}\varepsilon_0}{N} \int_0^h E_{h,\kappa,x}^2dz,
    \quad\text{and}\quad
    \Gamma_{eh} = \frac{L_y \tilde{\Lambda}\varepsilon_0}{N} \int_0^h E_{e,\kappa,y}E_{h,\kappa,x}dz.
    \label{eq:first_gamma_pq}
\end{equation}
We recall that the modes have been initially normalized by Eq.~\eqref{eq:orthogonality_te_tm}, thus the term $\Gamma_{pq}$ are dimensionless. Following previous analysis, we can rewrite the coupling matrix in the base of \textit{bare} states $(\Psi_{e,+}, \Psi_{h,-}, \Psi_{e,-},\Psi_{h,+})$. The bare states are the even and odd standing waves, resulting from the superposition of two counter-propagating waves with wavevector $\pm\kappa$. In this base, the coupling matrix becomes block diagonal,
\begin{equation}
    C = \frac{1}{2} \frac{\omega_e^2(\kappa)}{c^2} 
    \begin{bmatrix}
	-\Gamma_{ee} &  i\Gamma_{eh} &  0 &  0\\
	-i\Gamma_{eh} & \Delta-\Gamma_{hh} &  0 &  0\\
	0 & 0 &   \Gamma_{ee} & -i\Gamma_{eh}\\
	0 & 0 &  i\Gamma_{eh} &  \Delta+\Gamma_{hh}\\
    \end{bmatrix}
    =
    \begin{bmatrix}
        C_1 & 0\\
        0 & C_2
    \end{bmatrix}
\end{equation}
with $\Delta = -\frac{2}{\Delta\varepsilon}\frac{\omega_h^2(\kappa) - \omega_e^2(\kappa)}{\omega_e^2}$. We can solve each blocks independently. We treat rigorously the block $C_1$, but similar method can be used for the second one. We subtract to the block $C_1$ the half trace, $\frac{1}{2} \text{Tr}[C_1] = \frac{1}{4}(\Delta - \Gamma_{ee} - \Gamma_{hh})\frac{\omega_e^2}{c^2}$ leading to the canonical form of the Jaynes-Cumming Hamiltonian \cite{haroche_exploring_2006},
\begin{equation}
    C_1 - \frac{1}{2} \text{Tr}[C_1]= 
    \frac{1}{2c^2}
    \begin{bmatrix}
	  -\delta\omega_1^2&  i\Omega^2\\
	-i\Omega^2 & \delta\omega_1^2
    \end{bmatrix}
\end{equation}
where we have introduce the detuning factor $\delta\omega_1^2 = \frac{1}{2} \omega_e^2(\Delta + \Gamma_{ee} - \Gamma_{hh})$ and an equivalent Rabi frequency $\Omega^2 = \Gamma_{eh}\omega_e^2$. The eigenvalues are taking the form of a generalized Rabi frequency $\delta\Omega_{1,\pm}^2$ with associated eigenvector $\bm{a}_{1\pm}^{(0)}$, given respectively by
\begin{equation}
    \delta\Omega_{1,\pm}^2 = \pm \frac{1}{2}\sqrt{\delta\omega_1^4 + \Omega^4},
    \label{eq:pertu_lambda_1} 
    \quad\text{and}\quad
    \bm{a}_{1\pm}^{(0)} =
    \begin{bmatrix}
	   i\Omega^2 \\
	   \delta\omega_1^2 \pm \sqrt{ \delta\omega_1^4 + \Omega^4 }
    \end{bmatrix}
\end{equation}
The square of the eigenfrequencies are, thus, given at the first order by
\begin{equation}
    \omega_{1,\pm}^2 =  \left(\omega_{e,+}^\prime\right)^2  - \frac{\Delta\varepsilon}{2}\delta\omega_1^2 \mp \frac{\Delta\varepsilon}{2} \sqrt{ \delta\omega_1^4 + \Omega^4 }
    \label{eq:pertu_omega_1}
\end{equation}
with $\left(\omega_{e,+}^\prime\right)^2 = \omega_{e}^2 \left( 1 + \frac{1}{2} \Delta\varepsilon  \Gamma_{ee} \right)$, the frequency of the transverse electric mode associated with the fast axis in the case of the anisotropic medium without TE/TM coupling and given by Eq.~\eqref{eq:first_omega_p}. According to the expressions of the eigenvectors in Eq.~\eqref{eq:pertu_lambda_1}, we can define the mixing angle $\varphi_{1,\pm}$ and relative phase $\chi_{1,\pm}$, for each eigenvectors of each system. Noting the identity
\begin{equation}
    \left(\delta\omega_1^2+\sqrt{\delta\omega_1^4+\Omega^4}\right)\left(\delta\omega_1^2-\sqrt{\delta\omega_1^4+\Omega^4}\right) = -\Omega^4,
    \label{eq:pertu_identity}
\end{equation}
so we can deduce
\begin{align}
\nonumber
    \abs{\frac{\delta\omega_1^2+\sqrt{\delta\omega_1^4+\Omega^4}}{\Omega^2}} = \abs{\frac{\Omega^2}{\delta\omega_1^2-\sqrt{\delta\omega_1^4+\Omega^4}}}, \\
    \arg\left[ \frac{\delta\omega_1^2+\sqrt{\delta\omega_1^4+\Omega^4}}{i \Omega^2} \right] = \arg\left[ \frac{i \Omega^2}{\delta\omega_1^2-\sqrt{\delta\omega_1^4+\Omega^4}} \right]
\end{align}
Therefore, we define the mixing angle $\varphi_1$ and relative phase $\chi_1$
\begin{equation}
    \tan\varphi_1 = \abs{\frac{\delta\omega_1^2+\sqrt{\delta\omega_1^4+\Omega^4}}{\Omega^2}}
    \quad\text{and}\quad
    \chi_1 = \arg\left[ \frac{\delta\omega_1^2+\sqrt{\delta\omega_1^4+\Omega^4}}{i \Omega^2} \right]
\end{equation}
Using Eq.~\eqref{eq:pertu_lambda_1}, it follows that the eigenvectors can be written as
\begin{equation}
    \bm{a}_{1,+}^{(0)} =
    \begin{bmatrix}
        \cos\varphi_1\\
        \sin\varphi_1 e^{i\chi_1}
    \end{bmatrix}
    \quad\text{and}\quad
    \bm{a}_{1,-}^{(0)} =
    \begin{bmatrix}
        \sin\varphi_1\\
        \cos\varphi_1 e^{-i\chi_1}
    \end{bmatrix}.
\end{equation}
Written more explicitly,
\begin{subequations}
    \begin{empheq}[left=\empheqlbrace]{align}
        \ket{\Psi_{1,+}} &= \cos\varphi_1 \ket{\Psi_{e,+}} + \sin\varphi_1 e^{i\chi}\ket{\Psi_{h,-}}\\
        \ket{\Psi_{1,-}} &= \sin\varphi_1 \ket{\Psi_{e,+}} + \cos\varphi_1 e^{-i\chi}\ket{\Psi_{h,-}}
    \end{empheq}
\end{subequations}
For small detuning factor, $\abs{\delta\omega_1^2}\ll \abs{\Omega^2}$, the modes are located close to the anti-crossing point, thus the eigenvectors are
\begin{equation}
    \varphi_1 \rightarrow \frac{\pi}{4}
    \quad\text{and}\quad
    \chi_1 \rightarrow \pm\frac{\pi}{2}.
\end{equation}
The base of \textit{dressed} states by a superposition of TE and TM modes with opposite parity and in phase quadrature, \text{i.e} $(\Psi_{e,\pm}\pm i\Psi_{h,\mp})$. In other words, the polarization of the $\pm 1$-st diffractive orders is circular, corresponding to a Rabi oscillation between the TE even and TM odd stationary waves. We can also notice that, since the first diffractive orders propagate in different directions, they will carry opposite helicity. We recall that the electric field of the mode $\Psi_{e,+}$ is polarized along $\unitv{y}$ while the electric field of the $\Psi_{h,-}$ mode is polarized in the $xz$-plane. Thus for the $+1$-st diffractive order, we can deduce the Stokes parameters
\begin{equation}
    S_{1,\kappa} = \cos2\varphi_1, \quad
    S_{2,\kappa} = \sin2\varphi_1 \cos\chi_1, \quad
    S_{3,\kappa} = \sin2\varphi_1 \sin\chi_1.
\end{equation}

\subsection{Adiabatic Approximation Condition}
The validity of the perturbation theory implies that the perturbation must be smaller than the gap of energies between $E_p = E_{p,0}$ and the next diffractive order $E_{p,1}$,
\begin{equation}
    \Delta\varepsilon \abs{\omega_e^2(\kappa)} \abs{\Gamma_{eh}} < \frac{1}{2} \abs{\omega_e^2(3\kappa) - \omega_e^2(\kappa)}.
    \label{eq:pertu_cond_validity}
\end{equation}
The eigenfrequencies are complex-valued, but in general for leaky modes the imaginary part is several orders of magnitude smaller than the real part. In our example, it one order of magnitude smaller, so taking the square of the eigenfrequencies leads to a two order of magnitude difference. Therefore we approximate the absolute value by the real part, $\abs{\omega_e}\approx \real[\omega_e]$. Applying a first order Taylor expansion to the right member,
\begin{equation}
    \real[\omega_e(3\kappa)] = \real[\omega_e(\kappa)] + 2\kappa \left.\frac{d \real[\omega_e]}{dk_x}\right|_{\kappa}
    \label{eq:pertu_taylor}
\end{equation}
Posing $v_g(\kappa) = \left.\frac{d\real[\omega_e]}{dk_x}\right|_{\kappa}$, we have finally,
\begin{equation}
    \Delta\varepsilon \real[\omega_e(\kappa)] \abs{\Gamma_{eh}}  < 2\kappa v_g(\kappa).
    \label{eq:pertu_cond_explicit}
\end{equation}
We recognize in the left-hand-side the Larmor frequency $\omega_L = \Gamma_{eh} \real[\omega_e(\kappa)]\Delta\varepsilon$. On the other hand, on the right-hand-side, we recognize the angular frequency of the rotated magnetic field, $\omega_B = 2\kappa v_g(\kappa)$. Consequently, Eq.~\eqref{eq:pertu_cond_explicit} becomes
\begin{equation}
    \frac{\omega_L}{\omega_B} < 1,
    \label{eq:pertu_cond_omega}
\end{equation}
which ressemble the traditional condition on adiabatic condition of spin-half particle in a rotating magnetic field \cite{bohm_geometric_2003}. Since the angular frequency of the rotation of the magnetic field is larger than the Larmor frequency, then the pseudo-spin is not locked on the magnetic field. In other word, the adiabatic approximation is not valid. To be in the adiabatic approximation, we should have
\begin{equation}
    \frac{\omega_B}{\omega_L} \ll 1,
    \label{eq:adiabatic_approx}
\end{equation}
which is only possible for small $\kappa$.

\subsection{Small Deflection - Case TE-TM mixing with higher diffractive orders}
We consider $\kappa/k \ll 1$, the condition~\eqref{eq:pertu_cond_validity} is therefore violated and one has to take into account the higher diffractive orders. We consider that for fix $\kappa$, there exist an integer $N$ such that
\begin{equation}
    \Delta\varepsilon \abs{c_{eh,-10}} < \frac{1}{2c^2} \left[ \omega_e^2(\kappa + 2N\kappa) - \omega_e^2(\kappa) \right].
    \label{eq:case_3_cond_valid}
\end{equation}
We apply the same methods as in the previous section, but this time we consider all the diffractive orders from $1$ to $N$. The operator is then,
\begin{equation}
    H^{(0)} = H_e
    \quad\text{and}\quad
    H^{(1)} = \delta H + \sum_{p,n}\frac{\Delta E_{p,n}}{\Delta\varepsilon}\Pi_{p,n},
    \label{eq:case_3_operator}
\end{equation}
with $\Delta E_{p,n} = -\frac{1}{c^2}[\omega_p^2(\kappa + 2n\kappa) - \omega_e^2(\kappa)]$. We decompose the solutions onto the subspace generated by TE and TM modes up to their $N$-th diffractive order,
\begin{equation}
    \Psi^{(j)} = \sum_{p,n} a_{p,n}^{(j)} \ket{\Psi_{p,n}}.
    \label{eq:case_3_decomp}
\end{equation}
Similarly to the previous case, the first order correction of the eigenvalues can be found as solution of an eigensystem
\begin{equation}
    E^{(1)} \bm{a}^{(0)} = C \bm{a}^{(0)}.
    \label{eq:case_3_eigen_sys}
\end{equation}
However, in this case the coupling matrix $C$ is no more $4\times 4$, but instead it is $4N \times 4N$. However, thanks to the particular perturbation we are considering most of the terms are null. Indeed, according to the selection rules~\ref{sec:selection_rules}, if $n-m \neq \pm 1$ then $c_{pq,mn} = 0$. This system of equation can be solved numerically to find the eigenvalues and the associated eigenvectors.

\begin{figure}[h]
    \centering
    \includegraphics{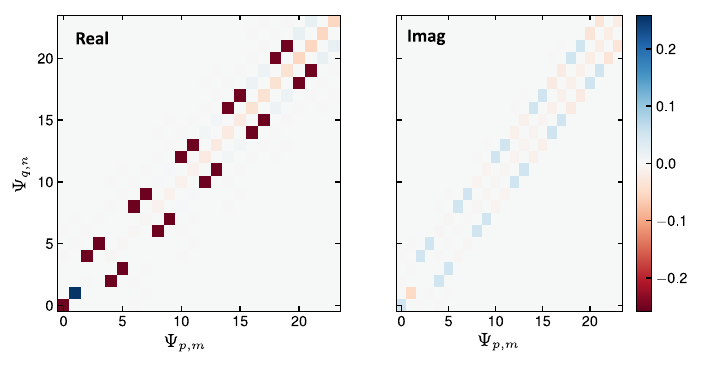}
    \caption[Coupling Matrix]{\textbf{Coupling Matrix in Dressed States Basis}. Real part and imaginary part of the coupling matrix exrpessed in the dressed state basis, for $N = 6$ and and deflection angle of $\theta = \SI{1}{\degree}$. The coupling matrix is block diagonal with the block, with a block $2\times 2$ corresponding to the gauge modes and tridiagonal-block coupling higher order modes.}
    \label{fig:coupling_matrix}
\end{figure}

In Fig.~\ref{fig:coupling_matrix}, we represent the coupling matrix expressed in the dressed states basis for $N = 6$. Clearly the matrix is block diagonal with the modes 

\section{Numerical Simulation}

\begin{figure}[h]
    \centering
    \includegraphics{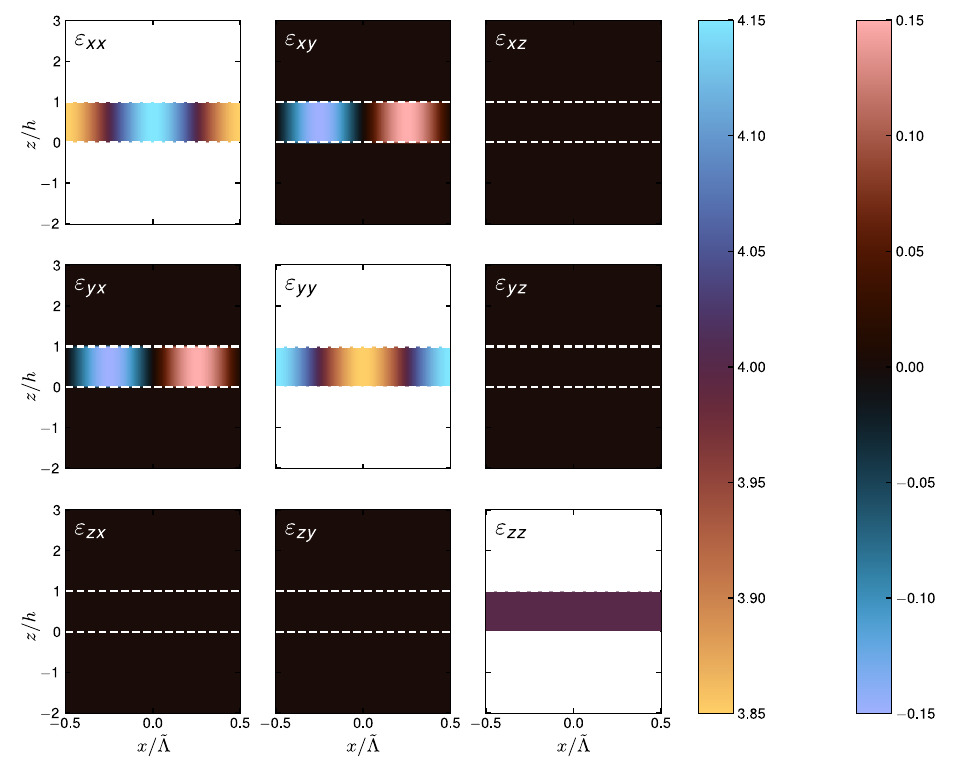}
    \caption[Permittivity of the Twisted Anisotropic Slab]{\textbf{Permittivity of the Twisted Anisotropic Slab}. Nine components of the permittivity tensor~\eqref{eq:phys_permittivity_bar}. The diagonal components vary between $\bar{\varepsilon}+\Delta\varepsilon = 4.15$ and $\bar{\varepsilon}-\Delta\varepsilon = 3.85$ (left colorbar). The off-diagonal components vary between $\pm\Delta\varepsilon$, with $\Delta\varepsilon = 0.15$ (right colorbar).}
    \label{fig:sch_permittivity}
\end{figure}

\bibliographystyle{unsrt}
\bibliography{ref}
\appendix

\section{Selection Rules: Expression of the coupling coefficients}\label{sec:selection_rules}
According to Eq.~\eqref{eq:first_cpq},
\begin{equation}
    c_{pq,mn} = \frac{L_y}{N} \varepsilon_0 \frac{\omega_e^2(\kappa)}{c^2} \int_0^{\tilde{\Lambda}}\int_0^h \bm{E}_{p,-\kappa,-m}\cdot M\bm{E}_{q,\kappa,n} dzdx	
    \label{eq:selet_cpq}
\end{equation}
with $N = \frac{1}{\norm{\Psi_{p,m}}\norm{\Psi_{q,n}}} \propto \frac{\alpha}{\varepsilon_0 L_y\tilde{\Lambda}}$ and
\begin{equation}
    M =
    \begin{bmatrix}
	\cos(2\kappa x) & \sin(2\kappa x) & 0\\
	\sin(2\kappa x) & -\cos(2\kappa x) & 0\\
	0 & 0 & 0
    \end{bmatrix}.
    \label{eq:selet_M_matrix}
\end{equation}
In the integral, the terms $e^{-i \kappa x}$ and $e^{i \kappa x}$ of each electric field components cancel each other. It remains a only a term $e^{2i(n-m)\kappa x}$ which factorize the integrand.
\begin{align}
    \nonumber
    \bm{E}_{p,-\kappa,-m}\cdot M\bm{E}_{q,\kappa,n} &= \left[ E_{p,-\kappa,-m,x}E_{q,\kappa,n,x} - E_{p,-\kappa,-m,y}E_{q,\kappa,n,y} \right] \cos(2\kappa x) e^{2i(n-m)\kappa x}\\
	& + \left[ E_{p,-\kappa,-m,x}E_{q,\kappa,n,y} + E_{p,-\kappa,-m,y}E_{q,\kappa,n,x} \right] \sin(2\kappa x) e^{2i(n-m)\kappa x}
\end{align}
We expand the cosinus and sinus in exponential terms and express the components of the electric field rotation basis $(\unitv{\sigma}_+, \unitv{\sigma}_-)$, it yields
\begin{equation}
    \bm{E}_{p,-\kappa,-m}\cdot M\bm{E}_{q,\kappa,n} = E_{p,-\kappa,-m,+}E_{q,\kappa,n,+} e^{2i(n-m+1)\kappa x} + E_{p,-\kappa,-m,-}E_{q,\kappa,n,-} e^{2i(n-m-1)\kappa x}
\end{equation}
If $n-m \neq \pm 1$, then it is clear that by integrating the $x$ variable over $\tilde{\Lambda}$, the integral will be null, thus
\begin{equation}
    c_{pq,mn} = 0
    \quad\text{for}\quad
    n-m \neq \pm 1.
    \label{eq:selet_cpq_null}
\end{equation}
Now, we can distinguish two cases, if $n-m-1 = 0$ and if $n-m+1 = 0$. We recall Eq.~\eqref{eq:iso_te_kx_m_kx} and Eq.~\eqref{eq:iso_tm_kx_m_kx}, thus
\begin{equation}
    E_{p,-\kappa,-m,x} = E_{p,\kappa,m,x}
    \quad\text{and}\quad
    E_{p,-\kappa,-m,y} = E_{p,\kappa,m,y}
\end{equation}
\textbf{Case $n-m = 1$}.
\begin{align}
    \bm{E}_{p,-\kappa,-m}\cdot M\bm{E}_{q,\kappa,m+1} &= E_{p,-\kappa,-m,+}E_{q,\kappa,m+1,+} e^{4i\kappa x} + E_{p,-\kappa,-m,-}E_{q,\kappa,m+1,-} 
\end{align}
Here the term in $e^{4i\kappa x}$ will go to zero after integration, thus
\begin{align}
    c_{pq,m(m+1)} = \frac{\omega_e^2(\kappa)}{c^2} \frac{L_y \varepsilon_0 \tilde{\Lambda}}{N} \int_0^h E_{p,\kappa,m,-}(z)E_{q,\kappa,m+1,-}(z) dz
\end{align}
\textbf{Case $n-m = -1$}. The integrand becomes
\begin{align}
    \bm{E}_{p,-\kappa,-m}\cdot M\bm{E}_{q,\kappa,m-1} &= E_{p,-\kappa,-m,+}E_{q,\kappa,m-1,+} + E_{p,-\kappa,-m,-}E_{q,\kappa,m-1,-} e^{-4i\kappa x} 
\end{align}
Here the term in $e^{-4i\kappa x}$ will also go to zero after integration, thus
\begin{align}
    c_{pq,m(m-1)} = \frac{\omega_e^2(\kappa)}{c^2} \frac{L_y \varepsilon_0 \tilde{\Lambda}}{N}\int_0^h E_{p,\kappa,m,+}(z)E_{q,\kappa,m-1,+}(z) dz
\end{align}
We recall that by definition, we have the identities,
\begin{equation}
    E_{e,\kappa,m,+} = -E_{e,\kappa,m,-} = -\frac{i}{\sqrt{2}}E_{e,\kappa,m,y}
    \quad\text{and}
    E_{h,\kappa,m,+} = E_{h,\kappa,m,-} = \frac{1}{\sqrt{2}}E_{h,\kappa,m,x}
\end{equation}
Thus
\begin{align}
    \nonumber
    c_{pp,m(m+1)} = c_{pp,(m+1)m},
    &\quad
    c_{pp,m(m-1)} = c_{pp,(m-1)m},\\
    c_{pq,m(m+1)} = - c_{qp,(m+1)m},
    &\quad
    c_{pq,m(m-1)} = - c_{qp,(m-1)m}.
\end{align}
In the particular case of the couple $(-1,0)$, we can identify also that $c_{eh,-10} = -c_{eh,0-1}$, since 
\begin{equation}
    E_{e,\kappa,m,y} = E_{e,\kappa,-m-1,y}
    \quad\text{and}\quad
    E_{h,\kappa,m,x} = E_{h,\kappa,-m-1,x}.
\end{equation}